\documentclass[
 reprint,
 preprintnumbers,
 amsmath,
 pre,
 amssymb,
 nofootinbib,
 aps,
]{revtex4-2}

\usepackage[pdftex]{graphicx}
\usepackage{wasysym}
\usepackage{amsfonts}
\usepackage{ifsym}

\usepackage{amsmath,amssymb,amsfonts,amscd,mathrsfs}
\usepackage{dsfont}

\usepackage{lipsum}
\usepackage{pifont}
\usepackage{graphicx}
\usepackage{placeins}

\usepackage{tikz-feynman}
 \tikzfeynmanset{compat=1.0.0}

\makeatletter
\newlength{\apb@width}
\newcommand{\autoparbox}[2][c]{\settowidth{\apb@width}{#2}\parbox[#1]{\apb@width}{#2}}

\makeatother

\newcommand{\namedref}[2]{\hyperref[#2]{#1~\ref*{#2}}}

\newcommand{\appref}[1]{\namedref{Appendix}{#1}}
\newcommand{\tabref}[1]{\namedref{Table}{#1}}
\newcommand{\figref}[1]{\namedref{Figure}{#1}}

\def\bZ {\mathbb{Z}}

\newcommand{\be}{\begin{equation}}
\newcommand{\ee}{\end{equation}}

\def\bea#1\eea{\begin{align}#1\end{align}}

\renewcommand{\Re}{\mathop{\mathrm{Re}}}
\renewcommand{\Im}{\mathop{\mathrm{Im}}}

\newcommand{\Csphere}{{}^\bullet\kern-1.2pt C}
\newcommand{\Ctorus}{{}^\circ\kern-1.2pt C}

\newcommand{\nn}{\nonumber}

\newcommand{\COMMENT}[1]{}

\newcommand{\neqa}{\nonumber\end{eqnarray}}
\newcommand{\la}[1]{\label{#1}}

\newcommand{\<}{{\langle}}
\renewcommand{\>}{{\rangle}}

\newcommand{\re}{\relax{\rm I\kern-.18em R}}

\def\su2{{SU(2)}}

\def\a{{\alpha}}

\def\[{\left[}
\def\]{\right]}

\def\a{\alpha}
\def\b{\beta}

\def\({\left(}
\def\){\right)}
\def\[{\left[}
\def\]{\right]}

\def\<{\langle}
\def\>{\rangle}

\def\i2{\frac{i}{2}}

\def\2F1{\,_2{\rm F}_1}

\usepackage{color}
\usepackage{graphicx}
\usepackage{dcolumn}
\usepackage{bm}
\usepackage{hyperref}

\usepackage{cancel}
\usepackage{ctable}
\usepackage{booktabs}
\newcolumntype{L}[1]{>{\raggedright\let\newline\\\arraybackslash\hspace{0pt}}m{#1}}
\newcolumntype{C}[1]{>{\centering\let\newline\\\arraybackslash\hspace{0pt}}m{#1}}
\newcolumntype{R}[1]{>{\raggedleft\let\newline\\\arraybackslash\hspace{0pt}}m{#1}}

\newcommand{\beq}{\begin{equation}}
\newcommand{\eeq}{\end{equation}}
\newcommand{\beqq}{\begin{equation*}}
\newcommand{\eeqq}{\end{equation*}}
\newcommand\beqa{\begin{eqnarray}}
\newcommand\eeqa{\end{eqnarray}}
\newcommand\beqaa{\begin{eqnarray*}}
\newcommand\eeqaa{\end{eqnarray*}}

\usepackage{pgfplots}
\usepgfplotslibrary{groupplots}
\pgfplotsset{compat=1.17}
\newcommand{\lP}{\ell_P}

\begin{document}

\preprint{CERN-TH-2026-378}

\title{ 
Tracking String Theory across Dimensions
}

\author{Elisabetta Armanini$^{\alpha}$}
\author{Andrea Guerrieri$^{\beta}$} 
\author{Kelian Häring$^{\gamma}$} 
\affiliation{$^\alpha$~Theoretical Physics Department, CERN, 1211 Geneva 23, Switzerland\\
Fields and Strings Laboratory, Institute of Physics, \'Ecole Polytechnique F\'ed\'erale de Lausanne (EPFL), CH-1015 Lausanne, Switzerland}
\affiliation{$^\beta$~Department of Mathematics, City St.~George's, University of London, Northampton Square, EC1V~0HB, London, UK}
\affiliation{$^\gamma$~Institute for Theoretical Physics, University of Amsterdam, 1090 GL Amsterdam, The Netherlands}

\begin{abstract}
In maximal supergravity the first correction to graviton scattering that depends on the UV completion is controlled by $\alpha_d$, the coefficient of the $\mathcal{R}^4$ term in the effective action. We use the S-matrix bootstrap to bound it from below in every dimension from eleven to five, and compare the bound with the minimum value predicted by String Theory. Below nine dimensions the graviton loops enter at the same order as $\alpha_d$ or before it, and in six and five dimensions the total cross section is infinite, as in Rutherford scattering. We overcome these obstacles by including the exact loops in the primal ansatz and by imposing positivity on wave packets. From eleven to seven dimensions the bound lies just below String Theory, and both change sign between eight and seven dimensions. We explore several observables for the amplitude at the minimum of $\alpha_d$, including the spectrum and cross section.

\end{abstract}

\pacs{Valid PACS appear here} 

\maketitle

\section{Introduction} \la{secstring}

If we could build a linear collider stretching from the Sun to Sirius, we could scatter protons at centre-of-mass energies comparable to the Planck scale.\footnote{Plasma accelerators have reached about $50$ GeV/m \cite{Blumenfeld:2007ph}. Sirius is about $10^{17}$ m away, hence $E_{\rm cm}\sim 50\ {\rm GeV/m}\times 10^{17}\ {\rm m}= 5\times10^{18}$ GeV.} At these energies the Standard Model is not sufficient: quantum gravity corrections become large, and we need a consistent UV description of matter coupled to gravity. String Theory provides one. Its eleven-dimensional limit, M-theory, has no adjustable parameters, but to describe our four-dimensional universe we have to compactify it, and the possible compactifications form a vast landscape, with estimates of $10^{500}$ vacua or more \cite{Douglas:2006es}. The Swampland program aims at distinguishing the low-energy theories that admit a UV completion with gravity from those that do not \cite{Vafa:2005ui,Ooguri:2006in,Palti:2019pca,vanBeest:2021lhn}.

The same distinction can be drawn at the level of observables, and in this work we focus on scattering amplitudes. From the top down, String Theory provides a landscape of amplitudes, one for each vacuum. From the bottom up, the S-matrix bootstrap assumes only that the amplitude admits a consistent UV completion, namely that it satisfies unitarity, crossing-symmetry and analyticity, and determines the region of amplitudes that these principles allow \cite{Paulos:2017fhb}. Comparing the two serves two purposes. First, it gives a model-independent consistency check of String Theory: in every dimension, its landscape must lie inside the allowed region. Second, it gives a measure of how much of this region String Theory covers.

\begin{figure}
    \centering
    \includegraphics[width=\linewidth]{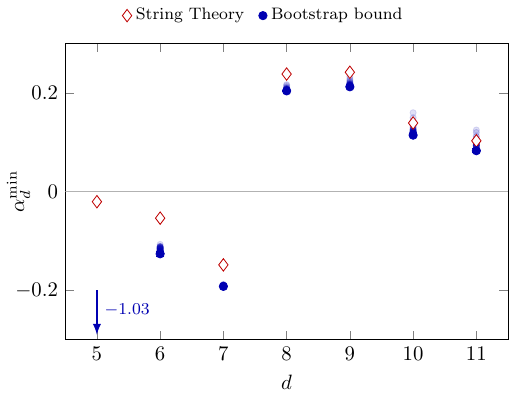}
    \caption{Minimum of $\a_d$ in each dimension, from the bootstrap (circles) and from String Theory and M-theory (diamonds). The shaded dots are the values at finite $N$, extrapolated in $L$, darker for larger $N$; in $d=6$ they include both choices of wave packets. The circles are their extrapolation in $N$, described in Appendix \ref{appconvergence}. In $d=5$ the minimum, $-1.03\pm0.11$, lies below the range shown, as the arrow indicates.}
    \label{figalpha}
\end{figure}

In this Letter we do this comparison for the scattering of gravitons in theories with maximal supersymmetry. We use the S-matrix bootstrap to bound the first correction to supergravity in every dimension from eleven to five, extending the results of \cite{Guerrieri:2021ivu,Guerrieri:2022sod} in nine, ten and eleven.\footnote{In $d=9$ the graviton loop is needed to satisfy unitarity close to threshold, as we show in Appendix \ref{apploops}. It was not included in \cite{Guerrieri:2022sod}.} Down to five dimensions, the minimum of this correction in String Theory lies above the bound, as shown in \figref{figalpha}, the difference seems to increase as the dimension decreases. String Theory passes the test. Moreover, in $d\leq10$ it contains arbitrarily large values of $\a_d$, at weak coupling, and it therefore covers almost all the allowed ones.

Our bounds stop at five dimensions because in $d=4$ the exclusive amplitude, with a fixed number of gravitons, vanishes due to infrared divergences \cite{Weinberg:1965nx}. At weak coupling there are dispersive bounds also in four dimensions, but they diverge logarithmically when the infrared cutoff is removed \cite{Caron-Huot:2022ugt}. Finite bounds can be obtained from infrared-safe amplitudes that depend on the resolution of the detector \cite{Bellazzini:2025bay}, or in AdS, which acts as a box \cite{Caron-Huot:2021enk}. How to extend the nonperturbative bootstrap to $d=4$ flat space, the most interesting case, is an important open question.~\footnote{An option is to consider energy correlators which are IR finite in $d=4$ \cite{Herrmann:2024yai,Chicherin:2025keq}}

Let us first introduce the scattering amplitude that we study. Maximal supersymmetry relates all the two-to-two amplitudes of the graviton multiplet to a single function $A(s,t,u)$, symmetric in the three Mandelstam invariants \cite{Boels:2012ie}. We normalize it as
\be
T=8\pi G_N\,s^4A(s,t,u)\,,\quad 16\pi G_N=(2\pi)^{d-3}\lP^{d-2}\,,
\la{norm}
\ee
which defines the Planck length $\lP$. Here $T$ is the amplitude for two incoming gravitons with the same circular polarization, which is preserved by the scattering. Supersymmetry implies that unitarity of $T$ is equivalent to two-particle unitarity for the whole multiplet, see Appendix \ref{appconv}. At low energy
\be
A=\frac{1}{stu}+\a_d\,\lP^{6}+\lP^{d-2}f_d(s,t,u)+\dots\,,
\la{lowenergy}
\ee
where the first term is the tree-level exchange of a graviton and $f_d$ is the one-loop amplitude, fixed by unitarity in terms of the tree-level exchange.\footnote{The term with $n$ loops scales as $s^{n\frac{d-2}{2}-3}$, and mixes with $\a_d$ only if $n(d-2)=6$. This happens at one loop in $d=8$ and two loops in $d=5$. In $d=8$ the one loop needs a scale $\mu$ in its logarithm, and $\a_8(\mu)=\a_8-\frac{\pi}{16}\log(\mu\lP)$. We use $\mu=1/\lP$, and the distance between the bound and String Theory does not depend on this choice. In $d=5$ the two loops are finite and need no scale, and $\a_5$ is defined by subtracting them, see \eqref{Aind5}.} The coefficient $\a_d$ multiplies the $\mathcal R^4$ term in the effective action, and depends on the UV completion.\footnote{$\mathcal R^4$ schematically denotes the contraction $t_8t_8R^4$ of four Riemann tensors with the tensor $t_8$ \cite{Gross:1986iv}, together with its supersymmetric completion.} This is the observable that we bound in different dimensions.

\section{String Theory predictions}
Let us now review the values of $\alpha_d$ predicted by String Theory. In eleven dimensions the amplitude is uniquely given by M-theory, where the leading correction is $\a_{11}=\pi^2/96$. It can be obtained from the one loop of eleven-dimensional supergravity compactified on a torus, matched to String Theory \cite{Green:1997di,Green:1997as,Russo:1997mk}, or from holography \cite{Chester:2018aca,Chester:2018dga}. In ten dimensions there are type IIA and type IIB String Theory, and $\a_{10}$ depends on the string coupling $g_s$. The minimum is reached in type IIB,\footnote{In type IIA the minimum is $0.1403$ \cite{Guerrieri:2021ivu}, slightly larger than in type IIB.} where $\alpha_{10}$ is a non-holomorphic Eisenstein series, 
\be
\a_{10}=\frac{1}{2^6}E_{3/2}(\tau,\bar{\tau})=\frac{1}{2^6}\sum_{(m,n)\neq(0,0)}\frac{(\Im\tau)^{3/2}}{|m\tau+n|^3}
\la{IIB} 
\ee
with $\tau$ the complexified string coupling $\tau= \chi + i/g_s$, where $\chi$ is the zero-mode of the RR-axion \cite{Green:1997tv}. This function is invariant under the duality group $SL(2,\bZ)$, and was reproduced from $\mathcal N=4$ SYM with localization \cite{Binder:2019jwn,Chester:2019jas}. 

In $d\leq9$ we consider M-theory compactified on a torus of dimension $11-d$, the only compact manifold that preserves all the supercharges. The coefficient $\a_d$ is then a function of the shape and size of the torus. In nine dimensions, for example, it depends on the area of a two-torus and on its shape, which is again a complex number $\tau$. For $d\leq8$ it depends also on the constant values of the three-form of eleven-dimensional supergravity along the torus.\footnote{In $d=8$, for example, there are six parameters for the metric of the three-torus and one for the three-form. In $d=5$ there is one more scalar, the dual of the three-form with all its indices in spacetime.} As $d$ decreases the duality group becomes larger, and $\a_d$ is given by the proper generalization of the Eisenstein series \cite{Green:2010wi,Pioline:2015yea}.
 
The relevant quantity we compare our results with is the minimum value of $\alpha_d$ predicted by String Theory, which we collect in \tabref{tabstring}. In $d=6,7,8$ it was found in \cite{Bossard:2023bhv}. In $d\geq6$ the minimum sits at a point of enhanced symmetry. In ten dimensions, for example, it is $\tau=e^{i\pi/3}$. In seven the moduli space is the space of five-dimensional lattices, and the minimum is the root lattice of $D_5$. For $d\geq8$ these points are proved to be global minima. In $d=6,7$ they are local minima, and are conjectured to be global \cite{Bossard:2023bhv}. Here we add a local minimum in $d=5$, which we have found numerically and is the lowest value we know, and the exact value in $d=6$. The functions are given in Appendix \ref{appstring}, and the derivations will be presented elsewhere \cite{theorypaper}.

\begin{table}[t]
\centering
\begin{tabular}{c@{\quad}l@{\quad}l@{\quad}c}
\toprule
$d$ & duality group & minimum at & $\a_d$ \\
\midrule
11 & none & & $0.1028$ \\
10 & $SL(2,\bZ)$ & $e^{i\pi/3}$ & $0.1389$ \\
9 & $SL(2,\bZ)$ & $e^{i\pi/3}$, finite radius & $0.2418$ \\
8 & $SL(3,\bZ)\times SL(2,\bZ)$ & fcc lattice, $e^{i\pi/3}$ & $0.2381$ \\
7 & $SL(5,\bZ)$ & $D_5$ lattice & $-0.1485$ \\
6 & $SO(5,5,\bZ)$ & $D_5$ point & $-0.0538$ \\
5 & $E_{6(6)}(\bZ)$ & numerical & $-0.0205$ \\
\bottomrule
\end{tabular}
\caption{Minimum of $\a_d$ over the moduli space of maximally supersymmetric compactifications. In $d=8$ the value depends on how we define $f_8$, see Appendix \ref{apploops}. The face-centred cubic (fcc) lattice and $D_5$ are described in Appendix \ref{appstring}.}
\la{tabstring}
\end{table}

\section{Numerical novelties: \\ 
loops and wave packets} \la{secnovel}
\noindent\textbf{Loops.} At low energy the one-loop term in \eqref{lowenergy} is of order $f_d\sim \lP^{d-2}s^{\frac{d-8}{2}}$, to be compared with $\a_d\,\lP^6$. Above eight dimensions it is subleading, and in \cite{Guerrieri:2021ivu,Guerrieri:2022sod} it was not included explicitly in the ansatz, it was captured approximately by the terms parametrizing the UV completion as their number increases. This is not sufficient in $d=9$, where without the loop unitarity is violated close to threshold, as we show in Appendix \ref{apploops}. In $d=8$ the loop is a logarithm at the same order as $\a_d$, and for $d<8$ it dominates over $\a_d$. The two-loop graviton is of order $g_d\sim \lP^{2(d-2)}s^{d-5}$, and in $d=5$ it also enters at the order of $\a_d$, see figure~\ref{fig: figorders} in Appendix~\ref{apploops}. We therefore include the relevant loops in the ansatz,
\be
\mathbb{A}=\frac{1}{stu}+\prod_{z=s,t,u}(1{+}\rho_z)^2\sum_{a+b+c\leq N}{}^{\!\!\!\!\!\!\!\prime}\;\;c_{abc}\,\rho_s^a\rho_t^b\rho_u^c+{\color{blue}\lP^{d-2}F_d}\,,
\la{ansatz}
\ee
where $z\ell_P^2=-\sigma^2 (\tfrac{\rho-1}{\rho+1})^2$
and $\sigma$ is a dimensionless parameter that we chose to be $\sigma=2$,\footnote{The bound does not depend on this choice when $N\to\infty$, see Appendix \ref{appconv}.}
the coefficients $c_{abc} \equiv c_{(abc)}$ are symmetric, and the $\Sigma'$ indicates that we remove redundant terms in the sum due to the on-shell condition $s+t+u=0$. The pre-factor $\prod(1{+}\rho_z)^2$ is added so that each term in the ansatz behaves as $s^{-2}$ in the Regge limit \cite{Guerrieri:2021ivu,Guerrieri:2022sod}. We denote the ansatz by $\mathbb{A}$ to distinguish it from the low-energy expansion \eqref{lowenergy}. 

The function {\color{blue}$F_d$} contains the one loop $f_d$, and in $d=5$ also the two-loops, i.e. $F_5\sim f_5 + \lP^3 g_5$. It must agree with them at low energy, and decay at high energy, since the partial waves of $f_d$ grow as $s^{d-2}$. As in \cite{Guerrieri:2020bto,Haring:2022sdp,Acanfora:2023axz}, where the logarithms of the one loop were included in the ansatz for massless pions, photons and neutral Goldstone bosons in four dimensions, we multiply the loops by functions of $\rho_z$, which have the same cuts. Schematically, for the one loop $f_d=c_d\sum_{x,y}B_d(x,y)$, a sum over the pairs of channels
\begin{align}
F_d(s,t)&\supset c_d\sum_{x,y}B_d(x,y)\,D(x,y)\Big(1{+}\!\!\sum_{p+q\geq m}\!\!b_{pq}\,\xi_x^p\,\xi_y^q\Big)\,,
\la{dressing}
\end{align}
with $\xi_z=1-\rho_z$. The factor $D$ decays as $s^{1-d}$ and compensates the growth of the partial waves. At low energy $\xi_z\propto\sqrt{-z}$, and the power $m$ is chosen such that the terms with $b_{pq}$ are of higher order than $\a_d$. These coefficients become additional variables of the bootstrap. In $d=5$ the two loops are included by a similar method. The one loop $f_d$ and the functions $F_d$ in full form and in each dimension are given in Appendix \ref{apploops}.

\begin{figure}
    \centering
    \includegraphics[width=1\linewidth]{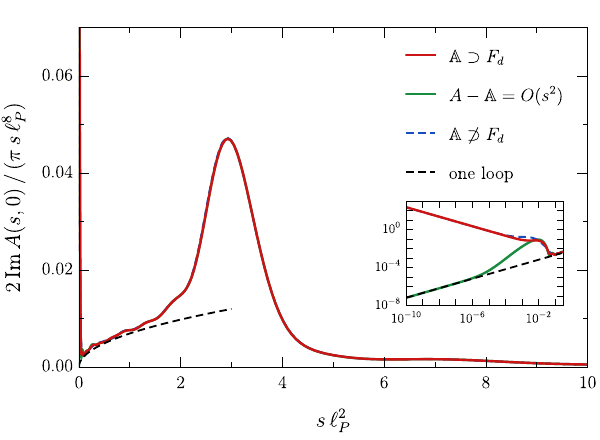}
    \caption{Comparison of the integrand of the sum-rule with and without including the one-loop $F_d$ in $d=11$. We also compare with changing the low-energy constraint \eqref{matching} so that the soft expansion is exact up to $f_d$. }
    \label{fig:d11withAndWithoutLoop}
\end{figure}

By construction, for any values of the coefficients $c_{abc}$ and $b_{pq}$, we imposes
\be
\mathbb{A}(s, \cos\theta)-A(s, \cos\theta)=O(s^{1/2})
\la{matching}
\ee
at fixed angle.\footnote{In $d=9$, we imposes $\mathbb{A}-A=O(s)$, see appendix~\ref{apploops}.} The ansatz is analytic and crossing symmetric, and it has the low-energy expansion \eqref{lowenergy} up to the order of $\a_d$, which is a linear function of the $c_{abc}$. The higher orders are not constrained. The higher orders are not constrained. In $d=10,11$ the loop is one of them, and the sum over $\rho$  can reproduces its shape: in $d=11$, for example, with and without the loop the integrand of the sum rule \eqref{sumrule} follows the one loop, see \figref{fig:d11withAndWithoutLoop}. What is left to impose is unitarity.

\vspace{0.2cm}
\noindent\textbf{Wave packets.}
We expand the amplitude in partial waves, $A=\sum_J n^{(d)}_J\,a_J(s)P^{(d)}_J(\cos\theta)$, with $P^{(d)}_J$ the Gegenbauer polynomials normalized to one in the forward direction. The definitions are in Appendix \ref{appconv}. Unitarity requires
\be
|S_J(s)|\leq 1\,,\qquad S_J=1+i\,8\pi G_N\,s^{\frac{d+4}{2}}a_J(s)\,,
\la{unitarity}
\ee
which we impose for $J\leq L$, $J$ even.
To control the high-spin behavior of the amplitude
\be
A_{> L}(s,x = \cos\theta) = \sum_{J > L} n^{(d)}_J a_J(s) P^{(d)}_J(\cos\theta)\,,
\ee
we impose \emph{wave packets} positivity constraint which act on the spin $J>L$.
The unitarity condition $2 \Im T = T^{\dagger} T \geq 0$ is applied on functions $\psi(n)$, with $n \in S^{d-2}$. For unitarity condition \eqref{unitarity} we consider fixed spin wave packets, that diagonalize the condition above. On higher spins $J > L$ we impose positivity by choosing different types of wave packets. Choosing $\psi = (\psi_1, \dots, \psi_m)$, the higher-spin positivity constraint is a positive-semidefinite condition
\be
M[\psi]_{ab}(s) = \int dn \, dn' \, \psi_a(n) \Im A_{> L} \, \psi_b(n')\,, \quad M[\psi] \succeq 0 \,.
\la{eq: MPsi}
\ee
In \cite{Guerrieri:2022sod} this version of \emph{positivity in the sky} was implemented by choosing plane waves $\psi_a$ in the direction $n \equiv n_a$ close to the forward one.\footnote{A similar Gram matrix constraint was recently used in CFT \cite{Chiang:2026ztb}.} The diagonal entries of $M$ are the forward value $\Im A_{> L}(s, t= 0)$. In $d = 6,5$ the cross section $\Im A(s, t = 0)$ diverges, as we discuss below, making the positivity condition with plane waves trivial. We need to consider different wave packets as explained in detail in Appendix \ref{appconv}.
In particular, one solution is to consider $\psi$ spread over a small range of angles, of size $1/W$, around the forward direction. $\Im A_{> L}$ is averaged over $\theta \lesssim 1/W$, instead of being evaluated at different fixed angles $n_a \cdot n_b = \cos\theta$. 
\begin{figure}[h!]
    \centering
    \includegraphics[width=0.8\linewidth]{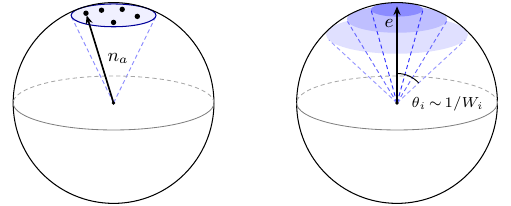}
    \caption{Illustration of the  different wave packets chosen to impose \emph{positivity in the sky} for $J > L$. On the left, we consider different plane waves centered around the direction $n \equiv n_a$, close to the forward one. On the right, we choose $\psi(n)$ centered around the axis $e$ and spread over a range of angles of size $1/W$. We represent different widths $W_i$.}
    \label{fig:sky_wavepackets}
\end{figure}
The average, given in Appendix \ref{appconv}, replaces each $P^{(d)}_J(\cos\theta)$ by $(1-1/W)^{2J}$. Denoting it by $\langle\Im A\rangle_W$, the condition \eqref{eq: MPsi} for a single $\psi$ chosen in this way reads
\begin{align}
\langle \Im A_{> L} \rangle_W = \sum_{J>L}n^{(d)}_J\Im a_J(s) \Big(1-\frac{1}{W}\Big)^{2J} \geq 0\,.
\la{packet}
\end{align}
The weights are positive and are close to one for $J\ll W$, while they suppress the spins $J\gg W$, such that the sum is finite in any dimension. Physically, we have replaced plane waves, which contain all impact parameters, by wave packets which contain only those up to $b\sim W/\sqrt s$. 

\section{Sum rules and troubles in lower dimensions} \la{sectroubles}
In $d\geq 9$ the positivity of $\a_d$ follows from a dispersion relation in the forward limit  $t\to 0$,
\be
\a_d=\frac{2}{\pi \lP^6}\int_0^\infty\frac{ds}{s}\,\Im A(s,0)\geq 0\,, ~~~ d=9,10,11\,.
\la{sumrule}
\ee
Since $T\propto s^4A$, this relation requires only that $T/s^4\to0$ at high energy. Gravitational amplitudes are expected to satisfy the stronger condition $T/s^2\to0$ at fixed $t<0$, which corresponds to dispersion relations with two subtractions \cite{Haring:2022cyf}. We derive \eqref{sumrule} in Appendix \ref{apploops}.

In lower dimensions $d \leq 8$, the sum rule \eqref{sumrule} has to be modified. The reason is that, the behavior of $\Im A(s,0)$, either makes the integral \eqref{sumrule} divergent since $\Im A\sim s^{d-8\over 2}$, or not well-defined since the cross-section diverges. In $d = 8,7$ it is sufficient to subtract the one-loop contribution in order to regularize the sum rule in the IR.
For example in $d = 7$
\begin{equation}
\alpha_7=\frac{2}{\pi \lP^6}\int_0^\infty\frac{ds}{s}\Big[\Im A(s,0)-\frac{\pi^2\lP^5}{24\sqrt{s}}\Big]\,.
\label{sumrule7}
\end{equation}
In $d = 6,5$ the forward limit of $\Im A$ does not exist. At large impact parameter $b$, gravitons scatter with a phase shift $\delta\sim s/b^{d-4}$, hence
\begin{equation}
\sigma_{\rm tot}\sim\int \!db\,b^{d-3}\,\delta^2\sim s^2\!\int\! db\,b^{5-d}\,.
\label{sigma}
\end{equation}
The cross section diverges logarithmically in $d=6$ and linearly in $d=5$. In order to write a sum rule for $\alpha_{6}, \alpha_5$ one needs to subtract the divergence before taking the forward limit, we present them in Appendix \ref{apploops}. In $d \leq 8$ then, the integrand in the sum rule for $\alpha_d$ does not have a definite sign, and the dispersive representation of $\alpha_d$ does not imply a positive dual bound.

In $d=5$ the situation is worse, because the partial wave expansion of the amplitude does not converge pointwise (at fixed angle)  but converges as a distribution \cite{Haring:2022cyf}. To see it explicitly, let us consider the tree-level graviton exchange responsible for this behavior. At large spin $n^{(d)}_J\sim J^2$,  $a_J^{\rm tree}\sim1/J$, while $P^{(d)}_J\sim1/J$, so the terms of the sum do not decrease with $J$. Explicitly, the sum over the spins up to $2M$ is
\be
\sum_{J=0,2,\dots}^{2M} n^{(d)}_J\,a_J^{\rm tree}(s)P^{(d)}_J(\cos\theta)=\frac{1}{stu}\times 2\sin^2\big((M+1)\theta\big)\,,
\la{treesum}
\ee
and oscillates between zero and twice the correct result. The large spins correspond to large impact parameters, $b\simeq2J/\sqrt s$, where in any UV completion the scattering is given by graviton exchange \cite{Amati:1987uf,Amati:1987wq,Muzinich:1987in,tHooft:1987vrq,Amati:1990xe,DiVecchia:2023frv,Haring:2024wyz}. The full amplitude therefore has the same behavior. 

\section{The bound on $\alpha_d$} \la{secbound}
We minimize $\a_d$ for increasing $N$ and $L$. We reach $N=36$ in all dimensions and $N=40$ in $d=7$--$10$, and $L=300$, or up to $L=500$ in $d=5,6$; the ranges are given in Appendix \ref{appconvergence}.
At fixed $N$ the minimum increases with $L$, as we add constraints, and at fixed $L$ it decreases with $N$, as we enlarge the ansatz. We extrapolate first in $L$ and then in $N$, as shown in Appendix \ref{appconvergence}. The results are
\begin{center}
\begin{tabular}{c@{\quad}c@{\quad}c}
\toprule
$d$ & bootstrap & String Theory \\
\midrule
11 & $0.083\pm0.004$ & $0.1028$ \\
10 & $0.114\pm0.003$ & $0.1389$ \\
9 & $0.2123\pm0.0011$ & $0.2418$ \\
8 & $0.2040\pm0.0005$ & $0.2381$ \\
7 & $-0.1921\pm0.0005$ & $-0.1485$ \\
6 & $-0.126\pm0.005$ (prel.) & $-0.0538$ \\
5 & $-1.03\pm0.11$ (prel.) & $-0.0205$ \\
\bottomrule
\end{tabular}
\end{center}
In every dimension the String Theory minimum is allowed, and in $d\geq7$ it lies close to the boundary. The distance between the two increases as we go down from eleven to seven dimensions.\footnote{In $d=9$ and $d=10$ the bounds are weaker than the estimates of \cite{Guerrieri:2022sod}, $0.223\pm0.002$ and $0.124\pm0.003$, respectively. In $d=9$ the bound of \cite{Guerrieri:2022sod} was obtained without the loop, and therefore depends on the lowest energy at which unitarity is imposed, see Appendix \ref{apploops}. }

In $d=5,6$ the extrapolation in both $N$ and $L$ is harder. In $d=6$ we have evidence that the lower bound exists, and our estimate is probably conservative. In $d=5$, instead, the convergence is so slow that we cannot claim that the bound is finite: the value that we quote assumes that it is. An independent fit of how the bounds scale with $L$ and $N$ is not conclusive, and we hope to report on this soon. In flux-tube theories in $d=2$ \cite{EliasMiro:2019kyf,Guerrieri:2024ckc}, once particle production kicks in, the low-energy Wilson coefficients cannot be bounded from $2\to2$ scattering alone. There this can be proven \cite{GuerrieriScotto}, while here we have no theorem.

The distance between the bound and String Theory could be due to particle production and black holes. At high energy and small impact parameter two gravitons form a black hole, and the scattering is very inelastic, while the condition $|S_J|\leq1$ allows inelasticity but does not require it. In $d\leq 9$ the theory at the minimum also contains charged states with mass close to the Planck scale, which can be produced in pairs. Imposing some of this information could bring the bound closer to String Theory, and we plan to explore it in the future \cite{theorypaper}.

\noindent\textbf{Numerics.} Besides the loops and the wave packets of Section \ref{secnovel}, we use larger ansatze than \cite{Guerrieri:2021ivu,Guerrieri:2022sod} and impose unitarity up to higher spins. Two tools facilitate this improvement. We solve each semidefinite problem with the solver scone \cite{Guerrieri:2026fih},\footnote{Early data at low spin $L$ and $N$ where obtained with SDPB \cite{Simmons-Duffin:2015qma,Landry:2019qug}} and we impose only the active constraints, with the package SLICE \cite{sliceloop}. With 1000 energies for every spin, unitarity gives about $2.5\times10^5$ constraints at $L=500$, but only a fraction are active at the minimum. SLICE finds them iteratively: it adds the most violated constraints until none is violated.

\section{Physical extremal scattering} \la{secphysical}
Having minimized $\a_d$ across dimensions, we can now study the amplitude sitting at the minimum.

\noindent\textbf{Graviball.} 
The amplitude that minimizes $\a_d$ contains a spin-zero resonance in every dimension we have analyzed. It appears as a zero of $S_0(s)$ at complex $s$ on the physical sheet. Where the scattering is elastic, it corresponds to a pole on the second sheet, see e.g. \cite{Correia:2025ozf, Bocchia:2026yfo} for recent discussions. This is the graviball of \cite{Blas:2020dyg,Guerrieri:2021ivu}. Its position moves smoothly with the dimension, as shown in \figref{figball}. If we write it as $s_*=M^2+iM\Gamma$, the graviball becomes lighter and broader as $d$ decreases, and in six dimensions $\Gamma$ is almost as large as $M$. In five dimensions the position has not converged yet, but $\Gamma$ is about twice $M$.

\begin{figure}[t]
    \centering
    \includegraphics[width=0.95\linewidth]{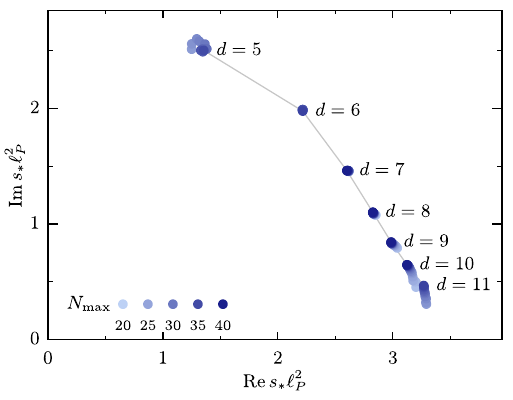}
    \caption{Position of the graviball, the zero of $S_0$ closest to the origin with positive real part, as a function of the dimension. The shaded dots represent the position of the graviball as $N$ increases at fixed $L = 300$ for $d \geq 7$. In $d = 6,5$ also higher values of $L$ are considered, but in five dimensions the position of the graviball is not yet converged.}
    \la{figball}
\end{figure}

\noindent\textbf{Cross section.}
The total cross section is defined as $\sigma_{\rm tot}=8\pi G_N s^3\Im A(s,0)$.
In $d=5,6$, as it diverges, we use the wave packets of \eqref{packet}, and define $\sigma_W=\langle\sigma_{\rm tot}\rangle_W$, leading to
\be
\sigma_W(s)=8\pi G_N\,s^3\sum_J n^{(d)}_J\Im a_J(s)\Big(1-\frac1W\Big)^{2J}\,.
\la{sigmaW}
\ee
This is the contribution to the cross section of the spins up to $J\sim W/2$, and it is finite. In $d\geq7$ we can take $W\to\infty$, and $\sigma_{W\to \infty}=\sigma_{\rm tot}$.

\begin{figure}[t!!]
    \centering
    \includegraphics[width=0.9\linewidth]{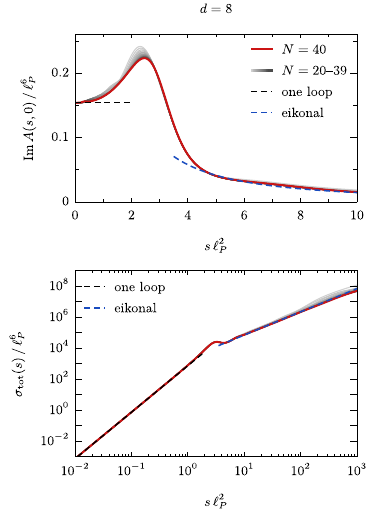}
    \caption{Forward imaginary part (top) and total cross section (bottom) of the amplitude at the minimum in $d=8$, at $L=300$, for $N=40$ (red) and $N=20$--$39$ (gray). Black dashed: the one loop $f_8$ of Appendix \ref{apploops}. Blue dashed: the eikonal \eqref{sigmaeik} with $W\to\infty$.}
    \label{fig:cross_section_d8}
\end{figure}

\begin{figure}[t!]
    \centering
    \includegraphics[width=0.9\linewidth]{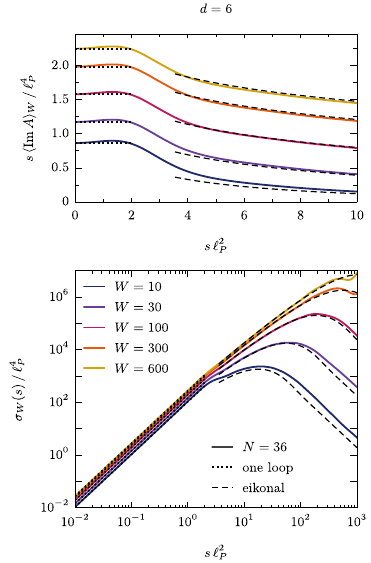}
\caption{The average $s\langle\Im A\rangle_W$ (top) and the cross section $\sigma_W$ of \eqref{sigmaW} (bottom) in $d=6$, for $W=10$--$600$, at $N=36$ and $L=400$. Dotted: the one loop $f_6$ of Appendix \ref{apploops}. Dashed: the eikonal \eqref{sigmaeik}.}
    \label{fig:cross_section_d6}
\end{figure}

In \figref{fig:cross_section_d8} we present the amplitude at the minimum  of $\alpha_d$ in $d=8$, and in \figref{fig:cross_section_d6} in $d=6$ using various $W$. Figures in other dimensions are in \appref{appextraPhysics}. In each plot, we compare with the expectation at low energy, given by the one loop $f_d$ of Appendix \ref{apploops}, and high energy using the eikonal \eqref{impact} with the tree-level phase \eqref{eikphase}. In $d=5,6$, the forward eikonal amplitude is smeared with the wave packet of width $W$ to obtain
\begin{equation}
    \sigma_W^{\rm eik}(s)=2\int d^{d-2}b\,\big[1-\cos2\delta^{\rm tree}(s,b)\big]\Big(1-\frac1W\Big)^{b\sqrt s}\,.
\la{sigmaeik}
\end{equation}

The wave packet cuts the integral off at $b\sim W/\sqrt s$, and at large $W$
\be
\sigma_W\simeq\begin{cases}4\pi G_N^2\,s^{3/2}\,W=\frac{\pi^3}{4}\lP^6\,s^{3/2}\,W\,, & d=5\,,\\[2pt] 2G_N^2\,s^2\log W=\frac{\pi^4}{2}\lP^8\,s^2\log W\,, & d=6\,,\end{cases}
\la{sigmaWlarge}
\ee
highlighting the divergence of the cross section \eqref{sigma}.

In \appref{appextraPhysics}, we present various other physical quantities: the partial wave $S_J(s)$ in the energy-impact parameter plane in $d=7,10$,  the phase shifts $\delta_J(s)$ in $d=8,11$ at fixed $s$ or $b$, and the leading Regge trajectory in $d=8$--$11$ as well as the cross sections in other $d$ not presented in the main text.

\section{Outlook}

The extremal amplitudes that we have studied in this Letter have no coupling dependence: they realize the weakest UV completion of the low-energy supergravity EFT. In this sense, they provide the strongest non-perturbative version of the \emph{species bound} \cite{Dvali:2007hz,vandeHeisteeg:2022btw,vandeHeisteeg:2023ubh,vandeHeisteeg:2023dlw} that follows from general principles alone. This logic has already been applied to weakly coupled setups, with interesting results \cite{Bern:2021ppb,Caron-Huot:2021rmr,Caron-Huot:2022ugt,Caron-Huot:2022jli,Caron-Huot:2024tsk,Caron-Huot:2024lbf}. The next step is to study higher-derivative operators, and the ideal target is $\beta_d\,D^4\mathcal{R}^4$. The ratio $\alpha_d/\beta_d$ is a proxy for the string coupling. By studying the allowed region of the two low-energy coefficients, we expect to interpolate between strong and weak coupling, where this region was studied in $d=10$ in \cite{Albert:2024yap}, as was done recently in \cite{Bocchia:2026yfo}. We expect to report on this soon \cite{theorypaper}.

\noindent 
 \section*{Acknowledgements}
 We thank Marco Maria Baccianti, Lorenz Eberhardt, Alessandro Georgoudis, Waltraut Knop, João Penedones, Leonardo Rastelli, Pedro Vieira, and Sasha Zhiboedov. 
 We thank Harish Murali for collaboration in the early stage of this project.
 EA is supported by the Swiss National Science Foundation through the projects 200020 197160 and 2000-1-240037.
 AG is supported by a Royal Society University Research Fellowship, URF/R1/241371. KH is funded by the European Union (ERC, \raisebox{-2pt}{\includegraphics[height=0.9\baselineskip]{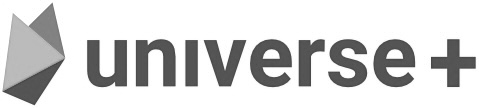}}, 101118787) and under the European Union’s Horizon 2020 research and innovation programme (grant agreement number 101115511). This work used the Dutch national e-infrastructure (Snellius) with the support of the SURF Cooperative.

The original code and the base of all this work was done by humans. 
We used Claude (Anthropic) as a coding assistant, for data analysis, checks of equations and editing under our supervision.

\small

\bibliographystyle{utphys}

\bibliography{biblio}

\clearpage
\appendix
\onecolumngrid

\section{Conventions and numerical setup} \la{appconv}
\noindent\textbf{Partial waves.} We follow the conventions of \cite{Correia:2020xtr}. With $x=\cos\theta=1+2t/s$, we write 
\be \label{pwexp}
A(s,t,u)=\sum_{J=0}^{\infty}n^{(d)}_J\,a_J(s)\,P^{(d)}_J(x)\,,\qquad
n^{(d)}_J=\frac{(4\pi)^{\frac d2}(d+2J-3)\,\Gamma(d+J-3)}{\pi\,\Gamma(\frac{d-2}{2})\,\Gamma(J+1)}\,,
\ee
where the sum runs over even $J$, because $A$ is symmetric in $t$ and $u$, and $P^{(d)}_J(x)={}_2F_1(-J,J+d-3;\frac{d-2}{2};\frac{1-x}{2})$, so that $P^{(d)}_J(1)=1$. The inverse is
\be
a_J(s)=\frac{\mathcal{N}_d}{2}\int_{-1}^1 dx\,(1-x^2)^{\frac{d-4}{2}}P^{(d)}_J(x)\,A(s,t,u)\,,\qquad \mathcal{N}_d=\frac{(16\pi)^{\frac{2-d}{2}}}{\Gamma(\frac{d-2}{2})}\,,
\ee
and the unitarity condition \eqref{unitarity} is equivalent to $2\Im a_J\geq 8\pi G_N\,s^{\frac{d+4}{2}}|a_J|^2$.
It is also convenient to define the phase-shift $\delta_J(s)$ through
\begin{equation}
    S_J(s) = e^{2 i\delta_J(s)}\,.
\end{equation}

\vspace{0.2cm}
\noindent\textbf{Impact parameter.} At large $s$ and large spin $J$ it is instructive to introduce the impact parameter representation. Defining the impact parameter $b=(2J+d-3)/\sqrt s$ and $q=\sqrt{-t}$, the partial wave expansion \eqref{pwexp} becomes
\be
A(s,t)\simeq\frac{i}{4\pi G_N s^3}\int d^{d-2}b\,e^{iq\cdot b}\big(1-e^{2i\delta(s,b)}\big)=\frac{i\,(2\pi)^{\frac{d-2}{2}}}{4\pi G_N s^3}\int_0^\infty db\,b^{d-3}\,\frac{J_{\frac{d-4}{2}}(bq)}{(bq)^{\frac{d-4}{2}}}\big(1-e^{2i\delta(s,b)}\big)\,,
\la{impact}
\ee
where $\delta_{J=b\sqrt s/2}(s)=\delta(s,b)+\dots$ at large $s$. The tree-level phase shift is
\be
\delta^{\rm tree}(s,b)=\frac{\Gamma(\frac{d-4}{2})}{2\pi^{\frac{d-4}{2}}}\,\frac{G_N\,s}{b^{d-4}}\,.
\la{eikphase}
\ee

\vspace{0.2cm}
\noindent\textbf{Supersymmetry and unitarity.} The four momenta span time and a plane. If we add one more direction of space, the 32 supercharges form the algebra of $\mathcal{N}=8$ supergravity in four dimensions, and each of the 256 states of the graviton multiplet has a definite helicity with respect to it \cite{Boels:2012ie}. All the amplitudes are then given by $8\pi G_N\,P\,A(s,t,u)$, where $P$ depends on the external states. For two incoming gravitons of helicity $+2$ and two outgoing ones with the same helicity, $P=s^4$, up to a phase that can be removed by the choice of the polarizations. This is the amplitude $T$ in \eqref{norm}.

The $256^2=2^{16}$ states of two particles with given momenta form a single irreducible representation of the supercharges, which commute with the S-matrix. Hence
\be
\mathcal{M}(p_1p_2\to p_3p_4)=T(s,t,u)\,\mathcal{U}(p_1p_2\to p_3p_4)\,,
\ee
where $\mathcal{U}$ is a unitary matrix acting on the $2^{16}$ states, fixed by supersymmetry. It satisfies $\mathcal{U}(l_1l_2\to p_3p_4)\,\mathcal{U}(p_1p_2\to l_1l_2)=\mathcal{U}(p_1p_2\to p_3p_4)$ for any intermediate momenta $l_1,l_2$. We can then remove it by a choice of basis for each pair of momenta, and the S-matrix becomes diagonal, with the same partial waves $S_J$ for all the states. The condition $|S_J|\leq1$ on the amplitude $T$ is therefore equivalent to two-particle unitarity for the full multiplet.

\vspace{0.2cm}
\noindent\textbf{Constraints.} We impose unitarity $|S_J(s)|\leq 1$ for $J=0,2,\dots,L$ at 1000 values of $s$ on a Chebyshev grid,
\be
s_k\lP^2=\sigma^2\tan^2\frac{\phi_k}{2}\,,\qquad \phi_k=\frac{\pi}{2}\Big(1-\cos\frac{\pi k}{1001}\Big)\,,\qquad k=1,\dots,1000\,,
\label{eq:cheb_grid}
\ee
where $\phi$ is the phase of $\rho_s$ on the cut, $\rho_s=e^{i\phi}$ and $\sigma=2$. At each of these energies we also impose the condition \eqref{eq: MPsi} on the spins $J>L$, with two different types of wave packets. \\

\vspace{0.1cm}
\noindent\textit{Plane waves.} 
For plane waves $\psi_a(n) = \delta(n,n_a)$ we take five directions $n_a$, and require that the matrix
\be
\Im A_{> L}(s,\cos\theta = n_a \cdot n_b)=\sum_{J>L}n^{(d)}_J\Im a_J(s)\,P^{(d)}_J(n_a\!\cdot n_b)=\Im A(s,n_a\!\cdot n_b)-\sum_{J\leq L}n^{(d)}_J\Im a_J(s)\,P^{(d)}_J(n_a\!\cdot n_b)
\ee
is positive semidefinite. At each energy the directions are drawn at random, with uniform distribution on the sphere $S^{d-2}$ inside a cone around the forward direction. The opening of the cone is such that for any two of them
\be
1-n_a\!\cdot n_b\,\leq\,\frac{1}{100}\,\min\Big(1,\frac1s\Big)\,.
\ee
The momentum transfer between them, $-t=\frac s2(1-n_a\!\cdot n_b)$, is then at most $1/200$ at any energy. We draw them once for each dimension, and use the same directions for all $N$ and $L$. \\

\vspace{0.1cm}
\noindent\textit{Wave packets of width $W$.} 
On the other hand, wave packets of width $W$ centered around the axis $e$ are constructed as
\be
\psi(n) = \frac{\Pi_r(e \cdot n)}{|S^{d-2}|}\,, \qquad \Pi_r(x)=\frac{1-r^2}{(1-2rx+r^2)^{\frac{d-1}{2}}}\,, \qquad r = 1-\frac{1}{W}\,,
\ee
with $\Pi_r(x)$ the Poisson kernel of the unit ball in $\mathbb{R}^{d-1}$. The wave packet $\psi(n)$ is centered around the axis $e$, with angular width $1-r=1/W$ around it. The difference between this wave packets and plane waves is illustrated in \figref{fig:sky_wavepackets}. With this wave packet, the positivity condition \eqref{eq: MPsi} becomes the average
\be
\frac{1}{|S^{d-2}|^2} \int \, dn \, dn' \, \Pi_r(e \cdot n) \left( \sum_{J > L} n^{(d)}_J \Im a_J(s) P^{(d)}_J(n \cdot n') \right) \Pi_r(e \cdot n') = \sum_{J > L} n^{(d)}_J \Im a_J(s) \,r^{2J}\,,
\ee
where we have used that the moments of the Poisson kernel $\Pi_r(x)$, with $x = e \cdot n'$, are
\be
\frac{1}{|S^{d-2}|} \int \, dn' \, \Pi_r(e \cdot n') P^{(d)}_J(n \cdot n') = P^{(d)}_J(e \cdot n) \frac{\int_{-1}^1dx\,(1-x^2)^{\frac{d-4}{2}}\,\Pi_r(x)P^{(d)}_J(x)}{\int_{-1}^1dx\,(1-x^2)^{\frac{d-4}{2}}} = r^J \, P^{(d)}_J(e \cdot n)\,.
\ee
With several widths $W_i$ around the same axis $e$, with $r_i=1-1/W_i$, the positivity condition \eqref{eq: MPsi} generalizes to
\be
M[\psi]_{ij}(s) = \frac{1}{|S^{d-2}|^2} \int \, dn \, dn' \, \Pi_{r_i}(e \cdot n) \left( \sum_{J > L} n^{(d)}_J \Im a_J(s) P^{(d)}_J(n \cdot n') \right) \Pi_{r_j}(e \cdot n') = \sum_{J>L}n^{(d)}_J\Im a_J(s)\,(r_ir_j)^J \succeq0\,.
\ee
In $d\geq 7$, where both choices of wave packets are possible, we use plane waves, which give a stronger constraint at the values of $L$ that we can reach. In $d=5,6$ we use a single width $W=2L$ and a pair of with $W=(L,2L)$ in $d=6$.

\vspace{0.2cm}
\noindent\textbf{High energy fixed spin.}  At large $s$ and fixed angle every term in the sum over $\rho$ in \eqref{ansatz} decays as $s^{-3}$, like the graviton exchange, while \eqref{unitarity} involves $S_J-1\propto s^{\frac{d+4}{2}}a_J$. We therefore impose that, at fixed spin, $S_J(s)$ has a finite limit as $s\to\infty$, and that $|S_J(\infty)|\leq1$ for $J\leq L$. The first condition removes all the slower powers of $s$ and the logarithms in $a_J$; it is linear in the $c_{abc}$, and we solve it exactly before the minimization as detailed in \cite{Guerrieri:2021ivu}. The unitarity for the point at infinity is also imposed $|S_J(\infty)|\leq1$. The functions $F_d$ do not enter, because the factors that multiply $f_d$ in $F_d$ make their contribution to $S_J$ vanish at high energy.

\section{Loops in each dimension} \la{apploops}
For $d\geq 6$ the one-loop amplitude is a sum over the three pairs of channels, \cite{Green:1982sw,Bern:1998ug}
\be \label{eq:fd}
f_d(s,t,u)=c_d\,\big[B_d(s,t)+B_d(s,u)+B_d(u,t)\big]\,,
\ee
and it is convenient to define
\be
\mathcal{L}(x,y)=\log\frac{(\sqrt{-x-y}+\sqrt{-x})(\sqrt{-x-y}+\sqrt{-y})}{\sqrt{xy}}\,,\qquad
\mathcal{Q}(x,y)=\big(\log(-x)-\log(-y)\big)^2+\pi^2\,.
\ee
The logarithms are evaluated with $x$ in units of $\lP^{-2}$. The functions are 
\begin{align}
d=11:\quad & c=\tfrac{\pi^4}{46080}\,, & B(x,y)&=-\frac{15(xy)^{5/2}}{(-x-y)^{7/2}}\,\mathcal{L}(x,y)-\frac{(-x)^{5/2}(3x^2+11xy+23y^2)+(-y)^{5/2}(23x^2+11xy+3y^2)}{(x+y)^3}\,,\nn\\
d=10:\quad & c=\tfrac{\pi^2}{960}\,, & B(x,y)&=\frac{x^2y^2}{2(-x-y)^3}\,\mathcal{Q}(x,y)+\Big[\frac{x^3}{(x+y)^2}-\frac{3x^2}{2(x+y)}\Big]\log(-x)+\Big[\frac{y^3}{(x+y)^2}-\frac{3y^2}{2(x+y)}\Big]\log(-y)-\frac{x^2+y^2}{4(x+y)}\,,\nn\\
d=9:\quad & c=\tfrac{\pi^3}{768}\,, & B(x,y)&=\frac{3(xy)^{3/2}}{(-x-y)^{5/2}}\,\mathcal{L}(x,y)-\frac{x\sqrt{-x}\,(x+4y)+y\sqrt{-y}\,(4x+y)}{(x+y)^2}\,,\nn\\
d=8:\quad & c=\tfrac{\pi}{192}\,, & B(x,y)&=-\frac{xy}{(x+y)^2}\,\mathcal{Q}(x,y)-\frac{2}{x+y}\big[x\log(-x)+y\log(-y)\big]\,,\\
d=7:\quad & c=\tfrac{\pi^2}{32}\,, & B(x,y)&=-\frac{\sqrt{-x}+\sqrt{-y}}{x+y}-\frac{\sqrt{xy}}{(-x-y)^{3/2}}\,\mathcal{L}(x,y)\,,\nn\\
d=6:\quad & c=\tfrac{1}{32}\,, & B(x,y)&=-\frac{\mathcal{Q}(x,y)}{x+y}\,.\nn
\end{align}
In $d=5$ the sum over the pairs collapses to a single term,
\be
f_5(s,t,u)=\frac{\pi^2}{16\sqrt{(-s)(-t)(-u)}}\,.
\ee

\vspace{0.2cm}
\noindent\textbf{The functions $F_d$.}  We now give the exact functions that enter the ansatz \eqref{ansatz}. They must agree with $f_d$ at low energy and decay at high energy. In all of them $\xi_z=1-\rho_z$, which at low energy is $\xi_z\simeq2\sqrt{-z}$.

In $d=7,8,9,10$ we replace $B_d(s,t)$ in $f_d$ \eqref{eq:fd} by
\begin{align}
B_d(s,t)&\to B_d(s,t)\,D(s,t)\Big[Q_d(\xi_s,\xi_t)+\sum_{m\leq p+q\leq 6}b_{pq}\,\xi_s^p\xi_t^q\Big]
+B_d(s,t)\sum_{m\leq p+q\leq 6}b'_{pq}\Big[D(u,t)\,\xi_u^p\xi_t^q+D(u,s)\,\xi_u^p\xi_s^q\Big]\,,\\
&D(x,y)=\Big[\frac{(1+\rho_x)(1+\rho_y)}{4}\Big]^{d-1}\,,\nn
\end{align}
with $b_{pq}=b_{qp}$, and similarly for the other two pairs. The exponent $d-1$ in $D$ compensates the growth of the partial waves, $s^{d-2}$. The integer $m$ is fixed by the low energy: a term with $p+q=m$ contributes to the amplitude at order $s^{(d-8+m)/2}$, which must be higher than the order of $\a_d$. Hence we need
\begin{align}
d=8,9,10,11:\quad & m=1\,, & Q_d&=1\,,\nn\\
d=7:\quad & m=2\,, & Q_7&=1+3\xi_s+3\xi_t\,,
\end{align}
where in $d=7$ the polynomial $Q_7$ is chosen so that $D\,Q_7=1+O(\xi^2)$.

In $d=6$ a single $B_6$ behaves as $\log^2(-t)$ in the forward limit, and only the sum over pairs has the correct $\log(-t)$. To preserve this cancellation we multiply the whole function $f_6$ by a common factor, equal to one at $s=0$, $t=0$ and $u=0$,
\be
F_6=f_6\,\frac{1}{(1+w)^3}\Big[1+\frac{w}{1+w}\sum_{a+b+c\leq 8}b_{abc}\,\rho_s^a\rho_t^b\rho_u^c\Big]\,,\qquad w=\sqrt{-s}\,\sqrt{-t}\,\sqrt{-u}\,.
\ee

In $d=5$ the order of $\a_5$ receives a contribution from two loops,
\be \la{Aind5}
A(s,t,u)=\frac{1}{stu}+\lP^3f_5(s,t,u)+\lP^6\big[\a_5+g_5(\theta)\big]+\dots
\ee
where $g_5$ is finite and depends only on the angle. It is a combination of multiple polylogarithms of weight four in the variable $\tan\frac\theta4$, with letters $0,\pm1,\pm i$. Near the forward limit, $|t|\ll|s|$,
\be
g_5(s,t)=-\frac{\pi^2}{384}\big[\log(-s)+\log(-u)\big]+\frac{\pi^2}{192}\log(-t)+\frac{\zeta(3)}{32}-\frac{\pi^2}{96}+\dots
\la{g5forward}\,.
\ee
The two-loop integrals converge in $d=5$, and $g_5$ does not depend on a scale or on the regularization. Hence $\a_5$, the constant left after subtracting the full two-loop amplitude, is unambiguous. 

The full expression is long, and it is available upon request. The one and two loops are multiplied by two different factors,
\begin{align}
F_5&=f_5\prod_{z=s,t,u}\Big(\frac{1+\rho_z}{2}\Big)^3\Big[Q_5+\sum_{p+q+r\geq4}b_{pqr}\,\xi_s^p\xi_t^q\xi_u^r\Big]
+\lP^3\,g_5\prod_{z=s,t,u}\Big(\frac{1+\rho_z}{2}\Big)^4\Big[1+\sum_{p+q+r\geq1}b'_{pqr}\,\xi_s^p\xi_t^q\xi_u^r\Big]\,,\\
Q_5&=1+\frac32\sum_z\xi_z+\frac32\sum_z\xi_z^2+\frac94\sum_{z<z'}\xi_z\xi_{z'}+\frac54\sum_z\xi_z^3+\frac94\sum_{z\neq z'}\xi_z^2\xi_{z'}+\frac{27}{8}\,\xi_s\xi_t\xi_u\,.\nn
\end{align}
The polynomial $Q_5$ is chosen so that $\prod_z\big(\frac{1+\rho_z}{2}\big)^3Q_5=1+O(\xi^4)$, since corrections up to order $\xi^3$ to $f_5\sim s^{-3/2}$ would mix with $\a_5$.  

We summarize in \tabref{tabloops} the loop terms that we use in the numerics.
\begin{table}[h]
\centering
\begin{tabular}{c@{\quad}c@{\quad}c@{\quad}c@{\quad}c}
\toprule
$d$ & $Q_d$ & $m$ & largest $p+q$ & $\mathbb{A}-A$ \\
\midrule
11 & $D\,Q_{11}=1+O(\xi^6)$ & 6 & 8 & $O(s^{1/2})$ \\
10 & 1 & 1 & 6 & $O(s^{3/2})$ \\
9 & 1 & 1 & 6 & $O(s)$ \\
8 & 1 & 1 & 6 & $O(s^{1/2})$ \\
7 & $1+3\xi_s+3\xi_t$ & 2 & 6 & $O(s^{1/2})$ \\
\midrule
6 & \multicolumn{3}{c}{$a+b+c\leq8$ in $F_6$} & $O(s^{1/2})$ \\
5 & \multicolumn{3}{c}{$p+q+r\leq10$ (one loop), $\leq5$ (two loops)} & $O(s^{1/2})$ \\
\bottomrule
\end{tabular}
\caption{The loop terms $F_d$ of the ansatz \eqref{ansatz} in the numerics, and the order to which $\mathbb{A}$ agrees with the low-energy expansion. In $d=9$ we also set to zero the terms of the sum over $\rho$ of order $s^{1/2}$, and in $d=10$ those of order $s^{1/2}$ and $s$. In $d=10,11$ these choices are stronger than needed to fix $\a_d$, and we verified that they do not change the result.}
\la{tabloops}
\end{table}

\begin{figure}[h!]
    \centering
    \includegraphics[width=0.5\linewidth]{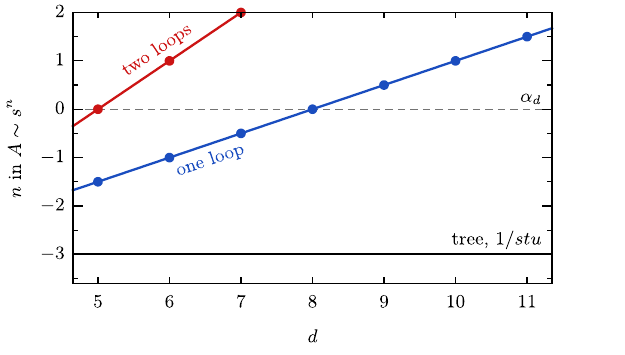}
    \caption{Power of $s$ at which each term enters the low-energy expansion of $A$ at fixed angle, as a function of the spacetime dimension $d$. $\alpha_d$ enters at the order $s^0$, the one-loop at $s^{\frac{d-8}{2}}$, the two-loops at $s^{d-5}$. The loops on or below the dashed line must be included in the ansatz to bound $\a_d$: in $d \leq 8$ the one-loop must be considered, and in $d = 5$ also the two-loops.}
    \label{fig: figorders}
\end{figure}

\vspace{0.2cm}
\noindent\textbf{Orders at low energy.} Each loop adds a factor $\lP^{d-2}s^{\frac{d-2}{2}}$ to the tree amplitude, so that $n$ loops enter at order 
\be
A_{n\text{-loop}}\sim s^{\,n\frac{d-2}{2}-3}\,,
\ee
while $\a_d$ is a constant. These powers are shown in \figref{fig: figorders}. To bound $\a_d$ we need one loop in $d\leq8$, and two loops in $d=5$.

\begin{figure}[h!]
    \centering
    \includegraphics[width=0.9\linewidth]{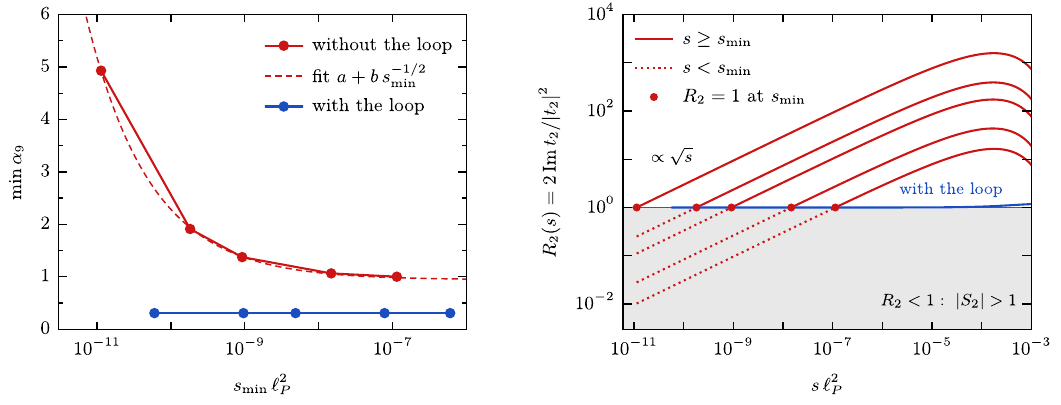}
    \caption{Data that show the need of the one-loop term in $d = 9$ to satisfy unitarity at low energy and correctly bound $\alpha_9$, improving the setup of \cite{Guerrieri:2022sod}. Unitarity is imposed on a grid in $s$ \eqref{eq:cheb_grid}, that starts with some $s_{\rm min}$. On the left: the value for the minimum of $\alpha_9$ grows as $s_{\rm min}^{-1/2}$ when the one loop is not imposed (red), while it stays constant when the one-loop term is included (blue). On the right: unitarity requires $R_2(s) \geq 1$. When the one loop is not imposed (red), unitarity is violated below $s_{\rm min}$ (dashed red), while $R_2(s) \geq 1$ for all $s$ when the one-loop term is added (blue).}
    \label{fig:smin_9d}
\end{figure}

\vspace{0.2cm}
\noindent\textbf{Unitarity at threshold and the loop in $d=9$.} 
In this paragraph we show how the one loop is needed in $d = 9$ in order to satisfy unitarity at low energy and correctly bound $\alpha_9$, even if the one-loop term appears after $\alpha_9$, see \figref{fig: figorders}.
The unitarity condition \eqref{unitarity} can be written as
\be
R_J(s)\equiv\frac{2\Im a_J(s)}{8\pi G_N\,s^{\frac{d+4}{2}}|a_J(s)|^2}\geq1\,.
\la{ratio}
\ee
At low energy the denominator is fixed by the tree-level exchange, $a_J(s)\sim s^{-3}$. If the first contribution to $\Im a_J(s)$ comes from a term of order $s^p$ in $A$, then
\be
R_J(s) \sim s^{\,p-\frac{d-8}{2}}\,.
\ee
The one loop has $p=\frac{d-8}{2}$, and it gives $R_J\to1$ for every spin. Without the explicit one loop $F_9$, the imaginary part comes from the expansion of $\rho_z$ in powers of $\sqrt{-z}$. At order $s^{1/2}$ the only symmetric combination is $\sqrt{-s}+\sqrt{-t}+\sqrt{-u}$. For $s>0$ its imaginary part does not depend on the angle, and it contributes only to $J=0$. The spins $J\geq2$ start at $p=1$, from terms such as $\sqrt{-s}\,(\sqrt{-t}+\sqrt{-u})$. Hence
\be
R_{J\geq2}(s)\sim s^{\,5-\frac d2}\,,
\ee
which grows at threshold in $d=11$, is constant in $d=10$, and vanishes as $s^{1/2}$ in $d=9$. Without the loop, unitarity in $d=9$ is therefore violated close to threshold, since $R_{J \geq 2}(s) \to 0$, as $s \to 0$.
In the numerics, we impose unitarity on a grid that starts at some $s_{\rm min}$ and the minimum of $\alpha_9$ depends on it, see \figref{fig:smin_9d}.
In particular, we find that the minimum of $\a_9$ grows as $s_{\rm min}^{-1/2}$ when $s_{\rm min}\to0$, while with the one loop $F_9$ included, it does not change, as shown in \figref{fig:smin_9d}. 

\vspace{0.2cm}
\noindent\textbf{Sum rules for $\a_d$.} We derive \eqref{sumrule}. At fixed $t<0$ the function $A(s,t,u)$ is analytic in $s$ away from the real axis, with one cut for $s\geq0$ and one for $u\geq0$, that is $s\leq-t$. 
We integrate $A/s$ over the circle $|s|=s_0$, with $s_0>-t$, and then we enlarge the circle. 
In gravity $T/s^2\to0$ at large $|s|$ and fixed $t<0$ valid in $d\geq 5$, as argued in \cite{Haring:2022cyf} using unitarity and the known physics of scattering at large impact parameters. Then $A\propto T/s^4$ decays, the circle at infinity does not contribute, and we can write
\be
\oint_{|s|=s_0}\frac{ds}{2\pi i}\,\frac{A(s,t)}{s}=\frac1\pi\int_{s_0}^\infty\frac{ds}{s}\,\Im A(s,t)+\frac1\pi\int_{s_0-t}^\infty\frac{ds}{s+t}\,\Im A(s,t)\,,
\la{arc}
\ee
where the second term is the cut in $u$, written as an integral over $s$ using the symmetry of $A$ under $s\leftrightarrow u$.

On the left-hand side we use the low-energy expansion. The coefficient $\a_d$ contributes $\lP^6\a_d$, and the one loop a term of order $\lP^{d-2}s_0^{(d-8)/2}$ when $t\to0$. In $d\geq9$ the latter vanishes for $s_0\to0$. If we first take $t\to0$ and then $s_0\to0$, the two integrals become equal, and we obtain \eqref{sumrule}.

In $d=7,8$ the one loop survives when $s_0\to0$, and must be subtracted. In $d=7$ the function $f_7(s,0)$ decays at infinity. It satisfies \eqref{arc} by itself, and the difference of the two relations is \eqref{sumrule7}. In $d=8$ the one loop is, in the forward limit,
\be
f_8(s,0)=-\frac{\pi}{192}\big[1+3\log(-s)+3\log s\big]\,,\qquad \Im f_8(s,0)=\frac{\pi^2}{64}\,,
\ee
with $s$ in units of $\lP^{-2}$. The integral \eqref{sumrule} then diverges logarithmically at $s\to0$, and is replaced by
\be
\a_8=\frac{\pi}{192}+\frac{2}{\pi\lP^6}\int_0^\infty\frac{ds}{s}\Big[\Im A(s,0)-\frac{\pi^2}{64}\frac{\lP^6}{1+s\,\lP^2}\Big]\,.
\ee
The scale in the subtraction is the one of the logarithms in $f_8$. With a different choice the constant $\pi/192$ changes.

In $d=6$ the one loop diverges in the forward limit,
\be
\Im f_6(s,t)=\frac{\pi}{16\,s}\Big(1+\log\frac{s}{-t}\Big)+\dots
\ee
but at fixed $t<0$ it decays at large $s$, and it satisfies \eqref{arc} by itself. We can then subtract it before taking $t\to0$, as in $d=7$,
\be
\a_6=\frac{2}{\pi\lP^6}\int_0^\infty\frac{ds}{s}\,\lim_{t\to0}\Big[\Im A(s,t)-\frac{\pi\lP^4}{16\,s}\Big(1+\log\frac{s}{-t}\Big)\Big]\,.
\la{sumrule6}
\ee
Here we have assumed that the limit exists, that is that the divergence of $\Im A$ is only the one of the one loop, as expected from the analysis of large impact parameters \cite{Amati:1987uf,Amati:1987wq,Amati:1990xe}

In $d=5$ we keep $t<0$ fixed, with $|t|\ll s_0\ll\lP^{-2}$, and compute the left-hand side of \eqref{arc} with the low-energy expansion \eqref{Aind5}. The one loop $f_5$ decays at large $s$ and satisfies \eqref{arc} by itself, so we subtract it. From \eqref{g5forward} the arc of $g_5$ contributes to $\frac{\pi^2}{192}\log\frac{-t}{s_0}+\frac{\zeta(3)}{32}-\frac{\pi^2}{96}$, and we obtain
\be
\a_5=-\frac{\zeta(3)}{32}+\frac{\pi^2}{96}+\frac{\pi^2}{192}\log\frac{s_0}{-t}+\frac{1}{\pi\lP^6}\bigg[\int_{s_0}^\infty\frac{ds}{s}+\int_{s_0-t}^\infty\frac{ds}{s+t}\bigg]\Big[\Im A(s,t)-\lP^3\,\Im f_5(s,t)\Big]+O\Big(\frac{|t|}{s_0}\log^2\frac{|t|}{s_0},(s_0\lP^2)^{\frac32}\Big)\,.
\la{sumrule5t}
\ee
This sum rule needs only \eqref{arc}. The two logarithms are cancelled by the two ends of the integral. At low energy the integrand tends to $\lP^6\,\Im g_5=\lP^6\frac{\pi^3}{384}$, which gives $-\frac{\pi^2}{192}\log s_0$. At high energy it gives $\frac{\pi^2}{192}\log(-t)$, as we show now.

The $\log(-t)$ comes from large $s$, where the integrand is constant up to $s\sim1/(\lP^3\sqrt{-t})$. To write it as an integral and take $t\to0$ inside it, we need $\Im A$ at large $s$ and small $t$. We assume this regime is well described by the eikonal amplitude \eqref{impact} with the tree phase \eqref{eikphase}, $\delta^{\rm tree}(s,b)=\pi\lP^3s/(8b)$, and subtract its term $\delta^2$, the one loop,
\begin{align}
\Im A(s,t)-\lP^3\Im f_5(s,t)&\simeq\frac{4}{\pi\lP^3s^3}\int_0^\infty db\,b^2\big[1-\cos2\delta^{\rm tree}(s,b)-2\delta^{\rm tree}(s,b)^2\big]\frac{\sin bq}{bq}\nn\\
&=-\frac{\pi^3}{192}\,\lP^6\,h(\lambda)\,,\qquad \lambda=\frac\pi8\,\lP^3\,s\sqrt{-t}\,,
\la{eikonal5}
\end{align}
where $h(\lambda)=\frac{3}{2\pi}\int_0^\infty\frac{d\delta}{\delta^4}\big[2\delta^2+\cos2\delta-1\big]\frac{\sin(\lambda/\delta)}{\lambda/\delta}$, with $h(0)=1$. For $\lambda\gg1$ only $b\lesssim1/q$ contributes, where $\delta^{\rm tree}\gg1$: there $1-\cos2\delta$ is bounded and the subtracted one loop dominates, so that $h\simeq\frac{3}{2\lambda}$; since the weight $2\delta^2+\cos2\delta-1$ is positive and $|\sin x/x|\le1$, $|h|\le1$ at all $\lambda$. Since $s\geq s_0\gg|t|$, the two integrals in \eqref{sumrule5t} are equal up to $O(|t|/s_0)$. With $-\log(s_0\lP^2)=\int_{s_0\lP^2}^\infty\frac{dx}{x(1+x)}+\dots$ and
\be
\int_0^\infty\frac{dx}{1+x}\,h(\kappa x)=-\log\kappa+\frac{17}{6}-2\gamma_E-\log2+\dots\,,\qquad \kappa=\frac\pi8\,\lP\sqrt{-t}\to0\,,
\la{hlog}
\ee
where $\kappa\,s\lP^2=\lambda$, we obtain
\begin{align}
\a_5=&-\frac{\zeta(3)}{32}+\frac{\pi^2}{96}\Big(\log\frac\pi4-\frac{11}{6}+2\gamma_E\Big)\nn\\
&+\frac{2}{\pi\lP^6}\int_0^\infty\frac{ds}{s}\,\lim_{t\to0^-}\Big[\Im A(s,t)-\frac{\pi^2\lP^3}{16\,s\sqrt{-t}}+\frac{\pi^3\lP^6}{192}-\frac{\pi^3\lP^6}{128}\,\frac{1}{1+s\lP^2}\Big]\,.
\la{sumrule5}
\end{align}
The constant $\frac{\pi^3\lP^6}{192}$ removes the large-$s$ limit of \eqref{eikonal5}, and the last term the remaining $\frac{\pi^3\lP^6}{384}+\frac{\pi^3\lP^6}{192}=\frac{\pi^3\lP^6}{128}$ at low energy. With a different scale in $1/(1+s\lP^2)$ the constant changes, as in $d=8$. The eikonal enters only through the constant in \eqref{hlog}. This form assumes that the limit $t\to0^-$ exists at each $s$, and that \eqref{eikonal5} holds at large $s$ and fixed $\lambda$, as expected from the analysis of large impact parameters \cite{Amati:1987uf,Amati:1987wq,Amati:1990xe,Haring:2024wyz}: the constant comes from $b\sim G_Ns$, where $\delta^{\rm tree}\sim1$ and the corrections to the tree phase are suppressed at large $s$.

Neither \eqref{sumrule6} nor \eqref{sumrule5t} has a positive integrand.

\section{String Theory minima} \la{appstring}
We collect here the functions whose minima are in \tabref{tabstring}. The derivations will be detailed in \cite{theorypaper}. For a lattice $\Lambda$ of unit volume in $n$ dimensions we define
\be
Z_\Lambda(s)=\sum_{v\in\Lambda,\,v\neq0}\frac{1}{|v|^{2s}}\,,
\ee
and its analytic continuation when $s\leq n/2$. In two dimensions, the lattice generated by $1$ and $\tau$, rescaled to unit volume, gives $Z_\tau(s)=\sum_{(m,n)\neq(0,0)}(\Im\tau)^s/|m\tau+n|^{2s}$. The coefficient of $\mathcal{R}^4$ is then \cite{Green:1997tv,Kiritsis:1997em,Green:2010wi}
\begin{align}
2^6\,\a_{10}&=Z_\tau(\tfrac32)\,,\nn\\
2^6\,\a_{9}&=\nu^{-3/7}Z_\tau(\tfrac32)+\tfrac{2\pi^2}{3}\,\nu^{4/7}\,,\nn\\
2^6\,\a_{8}&=\hat Z_{\Lambda_3}(\tfrac32)+2\hat Z_U(1)-2\pi\log(4\pi^2)+\tfrac{22\pi}{3}\,,\la{stringfunctions}\\
2^6\,\a_{7}&=Z_{\Lambda_5}(\tfrac32)\,,\nn\\
2^6\,\a_{6}&=\sum_{q\neq0,\,(q,q)=0}M(q)^{-3}\,,\nn\\
2^6\,\a_{5}&=2\zeta(3)\,E^{E_6}_{\mathbf{27};3/2}\,.\nn
\end{align}
Here $\nu$ is a power of the radius of the circle in Planck units, $\Lambda_n$ is a lattice in $n$ dimensions, and $U$ is a second modulus in the upper half plane. In $d=8$ both series have a pole, and the hats denote its subtraction with the conventions of \cite{Green:2010wi},
\begin{align}
\hat Z_{\Lambda_3}(\tfrac32)&=\lim_{s\to3/2}\Big[Z_{\Lambda_3}(s)-\frac{2\pi}{s-\frac32}\Big]+4\pi(1-\gamma_E)\,,\nn\\
\hat Z_U(1)&=\lim_{s\to1}\Big[Z_U(s)-\frac{\pi}{s-1}\Big]+2\pi(\log2-\gamma_E)\,.
\end{align}
The constant in $\a_8$ is fixed by our definition of $f_8$. In $d=6$ the sum is over the null vectors of the lattice $\Gamma^{5,5}$, regularized by analytic continuation, with $M(q)^2$ the quadratic form that depends on the moduli. In $d=5$ we have the Eisenstein series of $E_6$ in the representation $\mathbf{27}$.

The lattices that appear at the minima are shown in \figref{figlattices}. The lattice $D_n$ is the set of points of $\bZ^n$ whose coordinates have an even sum, rescaled to unit volume. In three dimensions it is the face-centred cubic lattice, and in five it is $D_5$. Together with the hexagonal lattice in two dimensions, they give the densest lattice packings of spheres. In a dense lattice all the vectors are long, and this makes the sum $Z_\Lambda$ small.

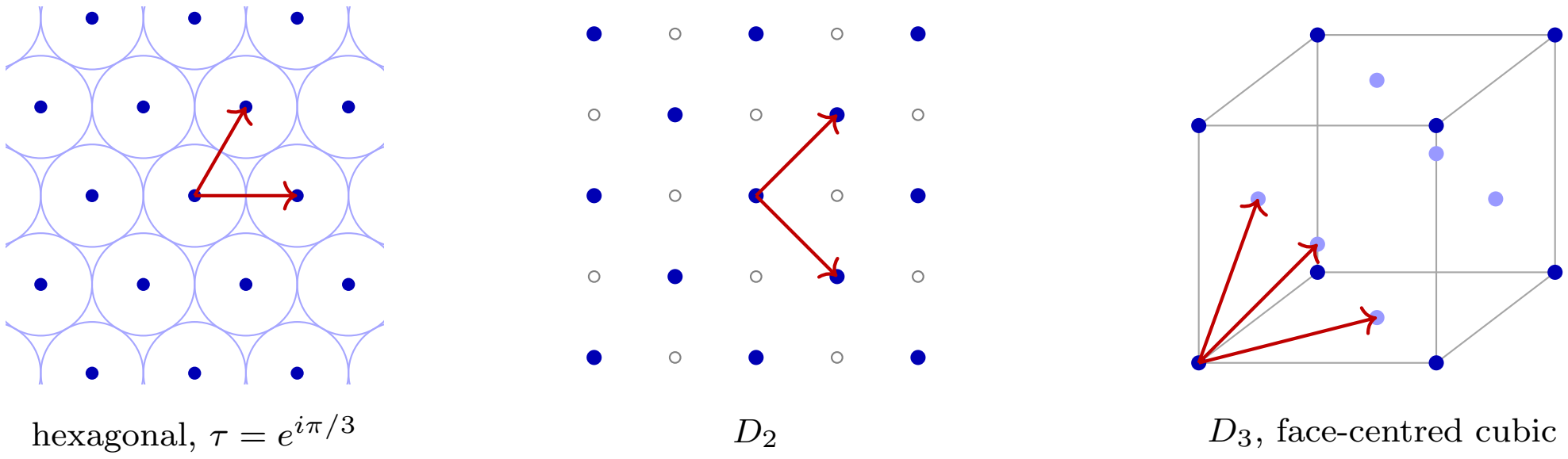
\begin{figure}[h!]
\centering
\begin{tikzpicture}[scale=0.9]
\begin{scope}
\clip (-1.75,-1.75) rectangle (1.75,1.75);
\foreach \m in {-4,...,4}{\foreach \n in {-3,...,3}{
 \draw[blue!35] ({0.95*(\m+0.5*\n)},{0.95*0.8660254*\n}) circle (0.475);
 \fill[blue!70!black] ({0.95*(\m+0.5*\n)},{0.95*0.8660254*\n}) circle (0.06);}}
\draw[->,red!75!black,thick] (0,0)--(0.95,0);
\draw[->,red!75!black,thick] (0,0)--(0.475,0.8227);
\end{scope}
\node at (0,-2.2) {\footnotesize hexagonal, $\tau=e^{i\pi/3}$};
\begin{scope}[xshift=5.2cm]
\foreach \m in {-2,...,2}{\foreach \n in {-2,...,2}{
 \pgfmathtruncatemacro{\k}{mod(\m+\n+4,2)}
 \ifnum\k=0 \fill[blue!70!black] (0.75*\m,0.75*\n) circle (0.07);\else \draw[gray] (0.75*\m,0.75*\n) circle (0.05);\fi}}
\draw[->,red!75!black,thick] (0,0)--(0.75,0.75);
\draw[->,red!75!black,thick] (0,0)--(0.75,-0.75);
\node at (0,-2.2) {\footnotesize $D_2$};
\end{scope}
\begin{scope}[xshift=9.3cm,yshift=-1.55cm,x={(1.1cm,0cm)},y={(0.55cm,0.42cm)},z={(0cm,1.1cm)}]
\foreach \a in {0,2}{\foreach \b in {0,2}{
 \draw[gray!70] (0,\a,\b)--(2,\a,\b); \draw[gray!70] (\a,0,\b)--(\a,2,\b); \draw[gray!70] (\a,\b,0)--(\a,\b,2);}}
\foreach \a in {0,2}{\foreach \b in {0,2}{\foreach \c in {0,2}{\fill[blue!70!black] (\a,\b,\c) circle (0.07cm);}}}
\foreach \a in {0,2}{\fill[blue!40] (\a,1,1) circle (0.07cm); \fill[blue!40] (1,\a,1) circle (0.07cm); \fill[blue!40] (1,1,\a) circle (0.07cm);}
\draw[->,red!75!black,thick] (0,0,0)--(1,0,1);
\draw[->,red!75!black,thick] (0,0,0)--(0,1,1);
\draw[->,red!75!black,thick] (0,0,0)--(1,1,0);
\end{scope}
\node at (11,-2.2) {\footnotesize $D_3$, face-centred cubic};
\end{tikzpicture}
\caption{Left: the hexagonal lattice, with the corresponding packing of discs. Centre: $D_2$, the points of $\bZ^2$ whose coordinates have an even sum. Right: the same rule in three dimensions gives the vertices and the centres of the faces of a cube, the face-centred cubic lattice. In five dimensions it gives $D_5$. The arrows generate each lattice.}
\la{figlattices}
\end{figure}

In $d=10$ the minimum is the hexagonal lattice, $\tau=e^{i\pi/3}$ \cite{Montgomery:1988}. In $d=9$ the dependence on $\tau$ is the same for every $\nu$, and minimizing over $\nu$ we obtain
\be
2^6\,\a_9^{\rm min}=\frac74\,a\,\Big(\frac{9a}{8\pi^2}\Big)^{-3/7}\,,\qquad a=Z_{e^{i\pi/3}}(\tfrac32)=8.8927\,.
\ee
In $d=8$ the two terms are minimized separately, by the face-centred cubic lattice \cite{Sarnak:2006} and by $U=e^{i\pi/3}$.

In $d=7$ the series does not converge, since $\frac32<\frac52$, and its continuation can be negative. The minimum is at the lattice $D_5$ \cite{Bossard:2023bhv}. The dual lattice $D_5^*$ is also a local minimum, and the two values differ by less than one part in a thousand. We have a computer-assisted proof that $\a_7(D_5)<\a_7(D_5^*)$, which will be presented in \cite{theorypaper}. In $d=6$ the minimum is at the point where $\Gamma^{5,5}$ contains two copies of $D_5$, one for each sign of $(q,q)$, and it has a closed form,
\be
\a_6=-\frac{5\sqrt2}{16}\frac{\zeta(3)}{\pi^2}\,.
\ee
That this is a local minimum follows from its symmetry. The symmetry group acts irreducibly on the 25 moduli, so the Hessian is proportional to the identity, and its trace is fixed by the Laplace equation $\Delta\a_6=-15\,\a_6$ \cite{Green:2010wi}. All the eigenvalues are equal to $-\frac35\a_6$, positive because $\a_6$ is negative. The points in $d=7$ and $d=6$ were found in \cite{Bossard:2023bhv}, where they are shown to be local minima and conjectured to be global. In $d=5$ we have minimized numerically over the 42 moduli, and found a local minimum with $\a_5=-0.0205357$. We do not know whether it is the global one.

\section{Physics of the amplitude} \la{appextraPhysics}
We collect here more properties of the amplitude at the minimum of $\a_d$: the cross section in all dimensions, the phase shifts in $d=8,11$, the partial waves in the plane of energy and impact parameter in $d=7,10$, and the leading Regge trajectory in $d=8$--$11$.

\begin{figure}[h!]
    \centering
    \includegraphics[width=\linewidth]{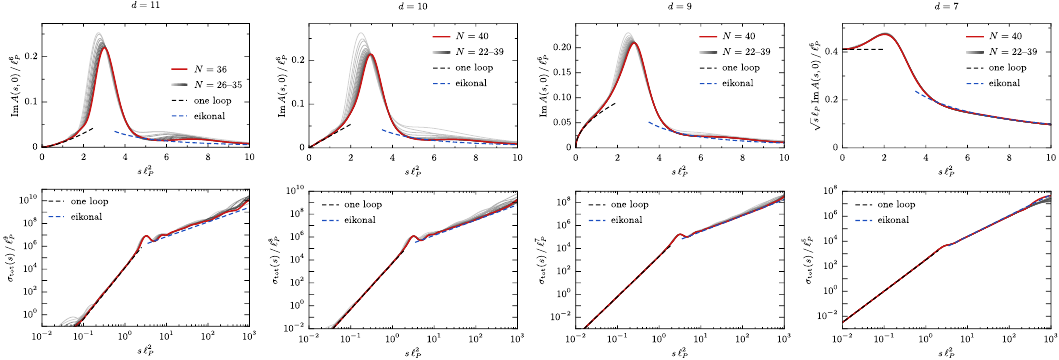}
    \caption{Plots of $\Im A(s,0)$ and of $\sigma_{\rm tot}(s)$ for the amplitude that minimizes $\alpha_d$ across dimensions $d = 11, 10, 9, 7$, as $N$ changes. At low-energy they follow the one-loop term, while at high-energy they reproduce the eikonal result.}
    \label{fig:cross_section_app_1}
\end{figure}

\begin{figure}[h!]
    \centering
    \includegraphics[width=0.82\linewidth]{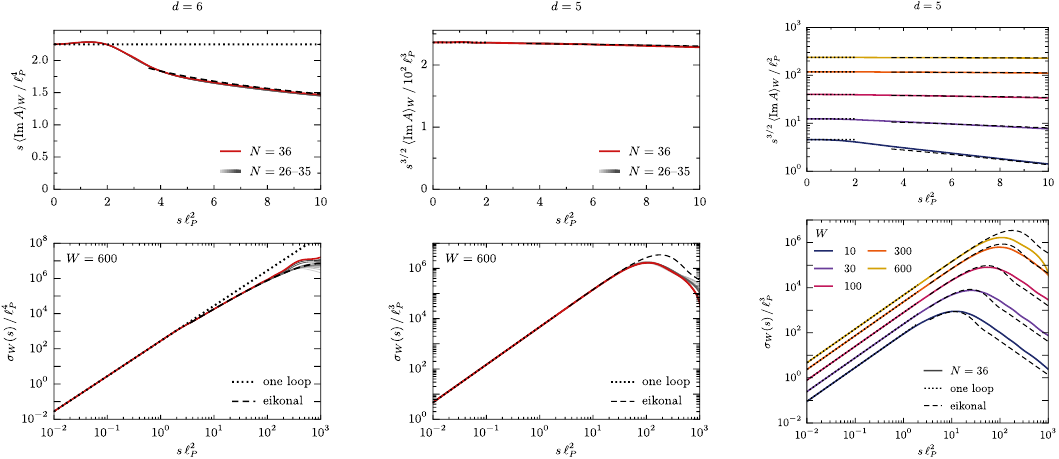}
    \caption{Plots of the averaged $\langle \Im A(s,0) \rangle_W$ and $\sigma_W(s)$ in $d = 6,5$ for the amplitude that minimizes $\alpha_d$ at fixed width $W = 600$ as $N$ changes. The last plot is done in $d = 5$ with different $W$, showing the divergence of the cross section as $W$ increases.}
    \label{fig:cross_section_app_2}
\end{figure}

\vspace{0.2cm}
\noindent\textbf{Cross section.} In this paragraph we complete the analysis of the cross section $\sigma_{\rm tot} = 8 \pi G_N s^3 \, \Im A(s,0)$ for the amplitude that minimizes $\alpha_d$ across dimensions, as $N$ changes. \figref{fig:cross_section_app_1} and \figref{fig:cross_section_app_2} complete \figref{fig:cross_section_d8} and \figref{fig:cross_section_d6} in the main text, with the same references: the one loop $f_d$ at low energies and the eikonal amplitude \eqref{sigmaeik} at high energies. The amplitudes in all dimensions match nicely, at low and high energy, the respective expected behaviors: the one loop threshold behavior is reproduced, while the eikonal, even if it is not imposed, is expected to be universal at high energy\cite{Amati:1987uf,Amati:1987wq,Amati:1990xe}.

In $d=5$ and $d=6$ we show $\sigma_W$ \eqref{sigmaW} at width $W=600$ for all $N$. The last plot shows $\sigma_W$ in $d=5$ at $N = 36$ for different values of $W$: as $W$ increases, the cross section diverges.

\begin{figure}[h!]
    \centering
\includegraphics[width=1\linewidth]{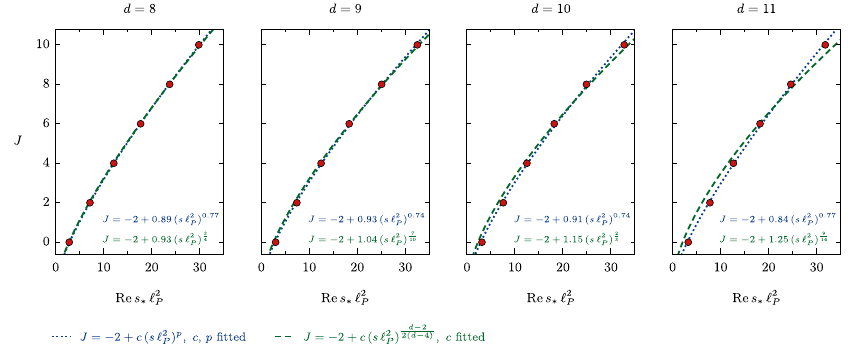}
    \caption{Leading Regge trajectory in $d=8$--$11$, at $N=36$ and $L=300$. The dots are, for each even $J\leq10$, the zero $s_*\lP^2$ of $S_J$; the one at $J=0$ is the graviball. Dotted: the fit $J=-2+c\,(s\lP^2)^p$ with $c$ and $p$ free. Dashed: the same with $p=\frac{d-2}{2(d-4)}$, the exponent of $8\pi G_N s^{\frac{d+4}{2}}a_J^{\rm tree}\sim1$, and $c$ free.}
    \label{fig:regge}
\end{figure}

\vspace{0.2cm}
\noindent\textbf{Leading Regge trajectories.}
The graviball is the first of a family of zeros of $S_J$ at complex $s$, one for each even $J$. \figref{fig:regge} shows, for each even $J\leq10$, the zero closest to the origin, at $N=36$ and $L=300$. We fit the trajectory assuming that the graviton is part of it. Since $a_J$ are the partial waves of $A$, in which the factor $s^4$ is removed, the graviton sits at $J=-2$, and we set $J(0)=-2$. In one fit the exponent is free, in the other it is fixed by the scale where the graviton exchange becomes strong, $8\pi G_N s^{\frac{d+4}{2}}a_J^{\rm tree}\sim1$, which at large $J$ gives $s\lP^2\sim J^{\frac{2(d-4)}{d-2}}$. 

\vspace{0.2cm}
\noindent\textbf{Comparison with Amati-Ciafaloni-Veneziano (ACV).}
At high energy and large spin, the partial waves can be compared with the expectations of ACV \cite{Amati:1987uf,Amati:1987wq,Amati:1990xe} in the plane of $s$ and $b$. At large $b$ the scattering is elastic, $|S(s,b)|\simeq1$: Born where $\delta^{\rm tree}\ll1$, and eikonal, $S\simeq e^{2i\delta^{\rm tree}}$, where $\delta^{\rm tree}\sim1$. The inelasticity is expected to start in $d\geq7$ from tidal excitation, at $b_{\rm tidal}/\lP\sim(s\lP^2)^{\frac{1}{d-2}}$, and in $d=5$ from the emission of gravitational waves, at $b_{\rm GW}/\lP\sim(s\lP^2)^{\frac{2}{3d-10}}$; in $d=6$ the two scale in the same way, see \cite{Haring:2024wyz} for a recent discussion. At smaller $b$, below the Schwarzschild radius $R_{\rm Schw}/\lP\sim(s\lP^2)^{\frac{1}{2(d-3)}}$, we expect black holes formation, and the scattering to be completely inelastic, $|S(s,b)|\ll1$, \cite{Banks:1999gd,Eardley:2002re,Amati:2007ak,Giddings:2009gj}.

\begin{figure}[h!]
    \centering
    \includegraphics[width=0.85\linewidth]{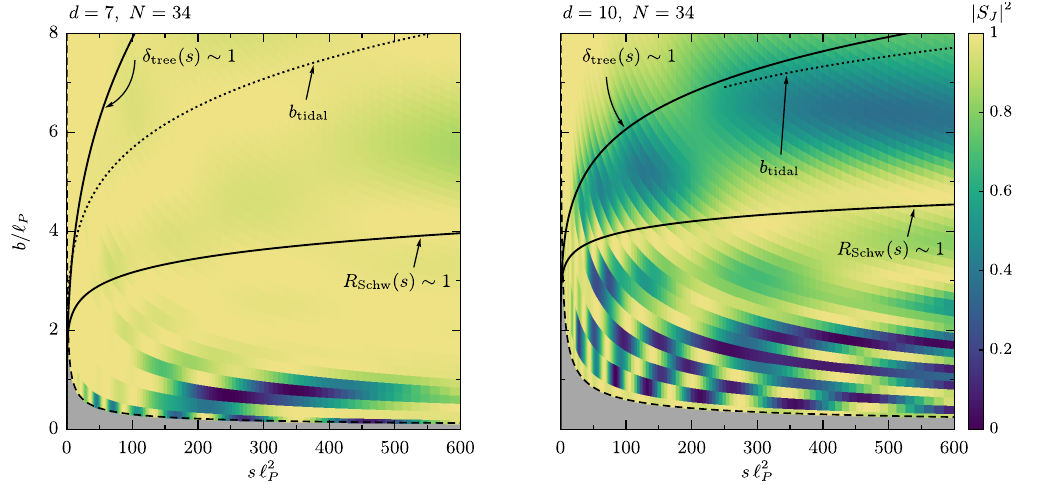}
    \caption{Plot of $|S(s,b)|^2$ in $d = 7$ (left) and $d = 10$ (right) at fixed $N = 34$ and comparison with predictions from ACV: the eikonal $\delta_{\rm tree} \sim 1$, the tidal inelasticity $b_{\rm tidal}\sim s^{1\over d-2}$ and the black hole formation $R_{\rm Schw} \sim 1$. Inelasticities seem to become more important as the dimension increases but, at the same time, as $d$ increases, convergence of $S_J$ in $N$ becomes harder, making it less straightforward to draw a conclusion.}
    \label{fig:absSJ_ACV}
\end{figure}

\begin{figure}[h!]
    \centering
    \includegraphics[width=0.85\linewidth]{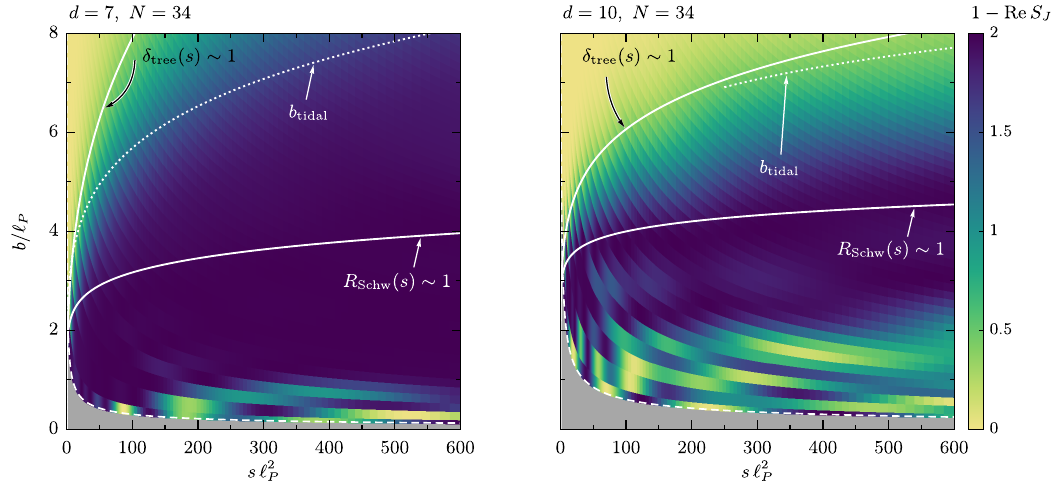}
    \caption{Plot of $1-\Re S(s,b)$ in in $d = 7$ (left) and $d = 10$ (right) at fixed $N = 34$ and comparison with predictions from ACV: the eikonal $\delta_{\rm tree} \sim 1$, the tidal inelasticity $b_{\rm tidal}\sim s^{1\over d-2}$ and the black hole formation $R_{\rm Schw} \sim 1$. Inelasticities seem to become more important as the dimension increases but, at the same time, as $d$ increases, convergence $S_J$ in $N$ becomes harder, making it less straightforward to draw a conclusion.}
    \label{fig:1minusRe_ACV}
\end{figure}

\begin{figure}
    \centering
    \includegraphics[width=0.8\linewidth]{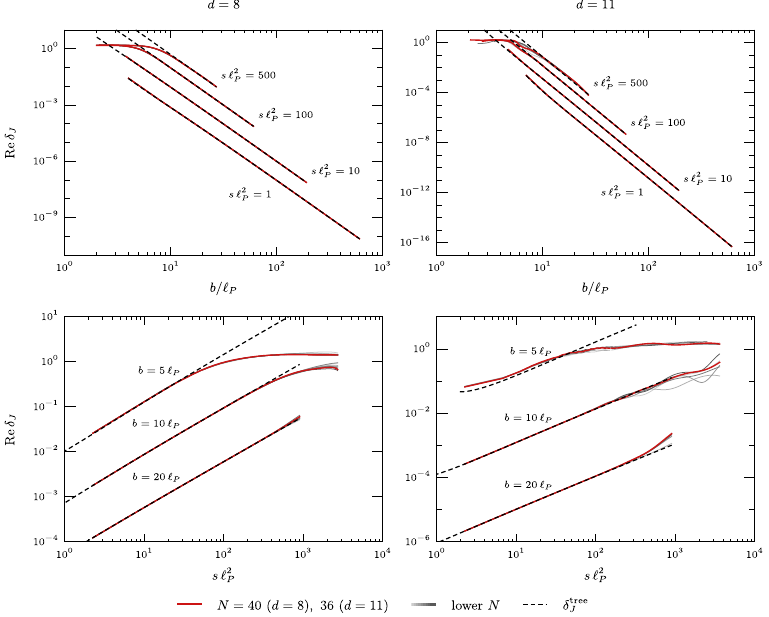}
    \caption{$\Re\delta_J$ in $d=8$ (left) and $d=11$ (right) at $L=300$, for $N=40$ and $N=36$ (red) and lower $N$ (gray). Top: fixed $s$, as a function of $b=(2J+d-4)/\sqrt s$. Bottom: fixed $b$, as a function of $s$, interpolated between neighbouring even $J$. Dashed: $\delta_J^{\rm tree}$.}
    \label{fig:ACV_delta_compare_d8_11}
\end{figure}

To make this comparison, we first show the ``ACV phase diagram'' of the extremal amplitude in $d=7,10$: $|S(s,b)|$ in \figref{fig:absSJ_ACV} and $1-\Re S(s,b)$ in \figref{fig:1minusRe_ACV}.\footnote{Similar plots were made with the data of \cite{Guerrieri:2022sod}, and recently in \cite{Das:2026hvv}. } In these figures, inelasticity seems to become more important as the dimension increases. To reach a finite conclusion, however, one needs to make sure that the amplitude is converged in $N$ and $L$. Convergence in $N$ for the partial amplitude $S_J$ is harder in higher dimensions, where the states seems to have a smaller width $\Gamma$, see \figref{figball} for the spin-$0$ graviball.  Then, to see how the amplitude leaves the Born regime, we plot slices of the diagram at fixed $s$ and at fixed $b$, and compare them with $\delta^{\rm tree}$, in $d=8,11$ (\figref{fig:ACV_delta_compare_d8_11}). It would be interesting to study these diagrams further, including their convergence. We postpone this to future work \cite{theorypaper}.


\FloatBarrier
\section{Convergence} \la{appconvergence}
We minimize $\a_d$ for $N$ up to 40 and $L$ up to 300, and in $d=5,6$ up to $L=500$. The ranges are given in \tabref{tabconv}. At fixed $N$ the minimum increases with $L$, since every new spin adds constraints, and at fixed $L$ it decreases with $N$, since the ansatz with $N$ contains the one with $N-1$. The two limits do not commute. At fixed $L$ a larger ansatz can exploit the spins above $L$, where unitarity is not imposed, and for $N\to\infty$ the minimum goes to $-\infty$. We therefore extrapolate first in $L$ at fixed $N$, and only then in $N$. For the same reason we expect the convergence in $L$ to become slower as $N$ increases.

\vspace{0.2cm}
\noindent\textbf{In $L$.} At fixed $N$ we follow \cite{Guerrieri:2021ivu,Guerrieri:2022sod}, and fit the largest values of $L$ with polynomials in $1/L$ of degree three and four, and with a power law,
\be
\a_d(N,L)=\a_d(N)+\sum_{k=1}^{4}\frac{b_k}{L^k}\,,\qquad \a_d(N,L)=\a_d(N)+\frac{b}{L^{p}}\,.
\la{Lfit}
\ee
The polynomials are fitted with small penalties on their coefficients, as in \cite{Guerrieri:2022sod}. Unlike there, we do not use an exponential in $L$, which converges too fast. Each function is fitted to the last $n$ values of $L$, for every $n$ from 6 to all values but the first three. We discard the few fits that do not follow the data, and keep a fit $f(L)$ only if it passes close to every value $L_i$ it is fitted to,
\be
\big|f(L_i)-\a_d(N,L_i)\big|\leq 5\,D\,,\qquad D=\a_d(N,L_{\rm max})-\a_d(N,L_{\rm max}-10)\,,
\la{Lcut}
\ee
where $D$ is the last increment, and if its limit lies above the last computed value, and not more than 50\% above it. We also discard power laws with $p<0.1$, whose limit our values of $L$ cannot determine.\footnote{Such a fit decreases only by a factor $2^{-p}>0.93$ when $L$ doubles. } We take for $\a_d(N)$ the plain average of the limits of the fits that we keep, and their spread as its uncertainty.\footnote{The extrapolation probably falls short of the limit: without the last five values of $L$ it comes out lower for most $N$. The true minimum may therefore be slightly higher than our estimates.} Since a larger ansatz can only lower the minimum, we also require $\a_d(N)$ not to exceed its value at the previous $N$: in order of increasing $N$, the limit of a fit that lies above that value is set to it. For each $N$ we keep between 20 and 55 fits, about half of them power laws. We show them in Figure \ref{figconvL}. The condition \eqref{Lcut} removes less than 1\% of the fits in $d=8$--$11$, and does not change the results there. In $d=7$ it removes 23\% of them, which would otherwise raise $\a_7$ by $0.01$.

We exclude the smallest values of $N$ in $d=7,10$, for which the increments $\a_d(N,L)-\a_d(N,L-10)$ stop decreasing within our range of $L$: at finite $N$ the ansatz cannot satisfy unitarity at arbitrarily large energy and spin \cite{Guerrieri:2022sod}. In $d=5,6$ the increments reach a minimum at some $L_*$ for the smaller values of $N$, and there we use only $L\leq L_*$. We also exclude the values of $N$ for which no fit passes the tests, and in $d\geq7$ those for which the extrapolation, $\a_d(N)-\a_d(N,L_{\rm max})$, exceeds 15\% of $|\a_d(N)|$.

\vspace{0.2cm}
\noindent\textbf{In $N$.} We fit the extrapolated values with
\be
\a_d(N)=\a_d+b\,\Big(\frac{N}{30}\Big)^{-c}\,,
\la{Nfit}
\ee
with equal weights and $c=4,5,6$, requiring $b\geq0$ and $a$ below every $\a_d(N)$. This range is suggested by the data: in $d=8$--$11$ a fit with $c$ free gives $c$ between 4.8 and 5.9. We quote the average of the three results, with the error
\be
\delta\a_d=\sqrt{\delta_c^2+\delta_L^2}\,.
\la{Nerr}
\ee
Here $\delta_c$ is half the difference between the results with $c=4$ and $c=6$, and $\delta_L$ is the largest change of the result when we replace $5\,D$ in \eqref{Lcut} with $2\,D$ or $10\,D$, combined in quadrature with half the change due to the condition that $\a_d(N)$ does not increase with $N$. The results are in \tabref{tabconv}, and we show the fits in Figure \ref{figconvN}.

We also tried other fits. We fitted the differences $\a_d(N-1)-\a_d(N)$ instead of the values, with a power law and with an exponential in $N$. We extrapolated in $L$ with a power law and an exponential only, with weights that account for the correlation between consecutive values of $L$, or we did not extrapolate in $L$ at all. We averaged all the fits in $L$ without the tests, with weights inversely proportional to their mean squared deviation from the data, as in \cite{Guerrieri:2022sod}, and we weighted the fit \eqref{Nfit} with the spread of the extrapolations in $L$. In $d=8$--$11$ all these variations give results within about the quoted errors.

\vspace{0.2cm}
\noindent\textbf{In $d=5,6,7$.} In these dimensions the values of $\a_d(N)$ extrapolated in $L$ do not decrease regularly with $N$, so the condition that they do not increase moves the result more than any other variation, and dominates its error. In $d=5,6$ the extrapolation in $L$ is far from the last data point, and we quote preliminary estimates; in $d=6$ we average the results of two choices of wave packets, with a single width and with two widths.

\vspace{0.2cm}
The values of $\a_d(N,L)$ will be included as ancillary files in the arXiv submission.

\begin{table}[h]
\centering
\begin{tabular}{c@{\quad}c@{\quad}c@{\quad}c@{\quad}c@{\quad}c@{\quad}c@{\quad}c}
\toprule
$d$ & $N$ & largest $L$ & $c=4$ & $c=5$ & $c=6$ & result & String Theory\\
\midrule
11 & 26--36 & 300 & $0.0784$ & $0.0834$ & $0.0867$ & $0.083\pm0.004$ & $0.1028$ \\
10 & 23--40 & 300 & $0.1115$ & $0.1146$ & $0.1167$ & $0.114\pm0.003$ & $0.1389$ \\
9 & 22--40 & 300 & $0.2111$ & $0.2124$ & $0.2133$ & $0.2123\pm0.0011$ & $0.2418$ \\
8 & 20--40 & 300 & $0.2034$ & $0.2042$ & $0.2044$ & $0.2040\pm0.0005$ & $0.2381$ \\
7 & 25--40 & 300 & $-0.1924$ & $-0.1920$ & $-0.1918$ & $-0.1921\pm0.0005$ & $-0.1485$ \\
6 & 26--37 & 270--500 & $-0.1277$ & $-0.1257$ & $-0.1249$ & $-0.126\pm0.005$ & $-0.0538$ \\
5 & 26--36 & 320--500 & $-1.031$ & $-1.031$ & $-1.031$ & $-1.03\pm0.11$ & $-0.0205$ \\
\bottomrule
\end{tabular}
\caption{Minimum of $\a_d$ extrapolated in $L$ and then in $N$, with the fit \eqref{Nfit} for three values of $c$. The second column gives the values of $N$ that we keep. In $d=6$ the values are the average of the two choices of wave packets. In $d=5,6$ the results are preliminary.}
\la{tabconv}
\end{table}

\begin{figure}[t]
\centering
\includegraphics[width=\textwidth]{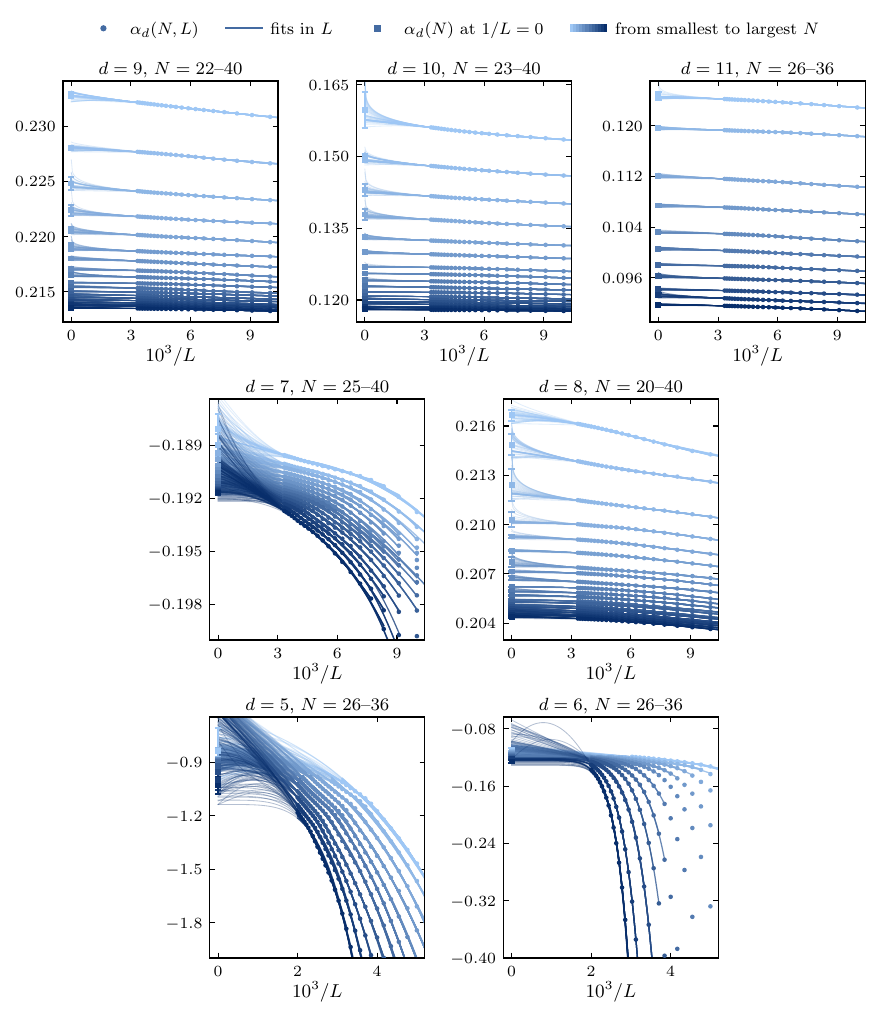}
\caption{Minimum of $\a_d$ at fixed $N$ as a function of $1/L$, for the values of $N$ that enter the fit \eqref{Nfit}, lighter for smaller $N$. The lines are the fits \eqref{Lfit} that we keep, darker on the values of $L$ they are fitted to and faint beyond. At $1/L=0$ we show $\a_d(N)$, with the spread of the fits and the condition that it does not increase with $N$. In $d=5,6$ we use $L\leq L_*$, and in $d=6$ the single width $W=2L$.}
\la{figconvL}
\end{figure}
\begin{figure}[t]
\centering
\includegraphics[width=\textwidth]{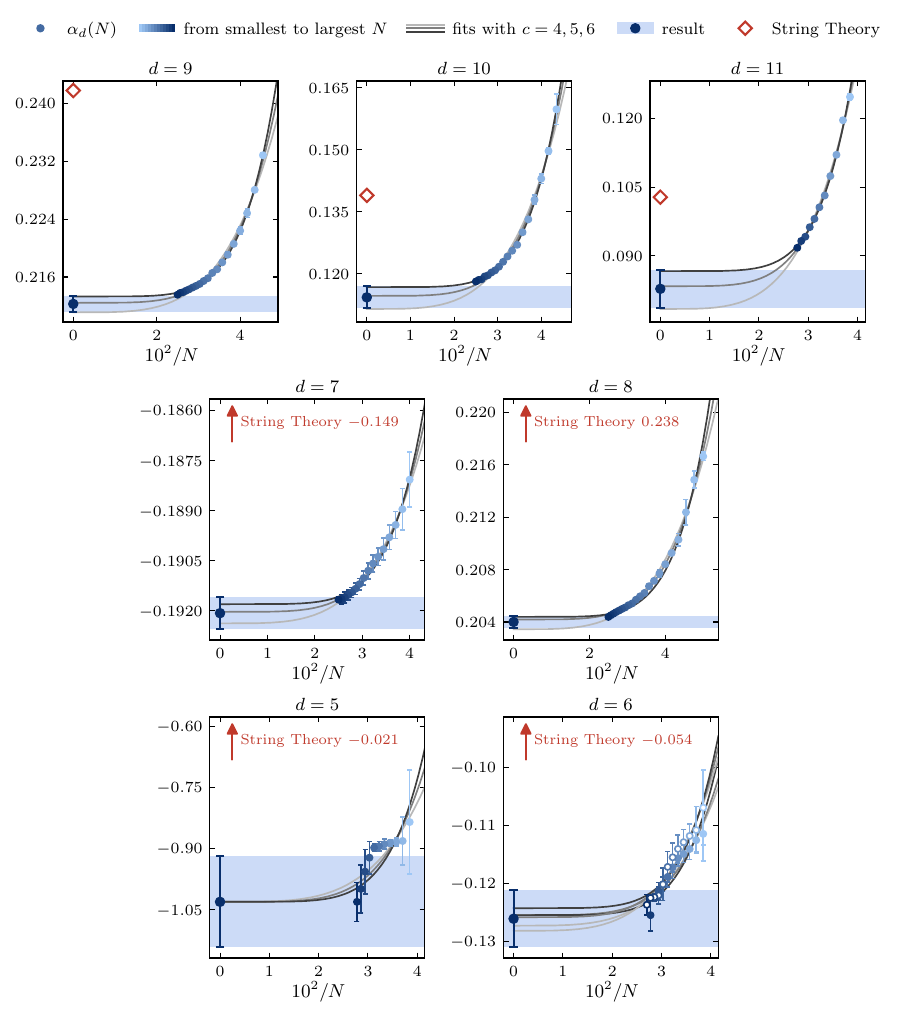}
\caption{Extrapolation in $N$. The points are $\a_d(N)$, extrapolated in $L$ as in Figure \ref{figconvL}, with the spread of the fits in $L$ as error bar, lighter for smaller $N$. The grey lines are the fits \eqref{Nfit} with $c=4,5,6$, lighter for smaller $c$. At $1/N=0$ we show the result with its error \eqref{Nerr}, also as a band, and the String Theory minimum; an arrow gives its value when it lies above the range shown. In $d=6$ the filled points use the single width $W=2L$, and the open ones the two widths $W=L$ and $W=2L$.}
\la{figconvN}
\end{figure}

\twocolumngrid

\end{document}